\pdfoutput=1
\documentclass[letterpaper]{article} % DO NOT CHANGE THIS
\usepackage[preprint]{aaai2027}  % arXiv preprint option (removes AAAI copyright footer)
\usepackage[hyphens]{url}  % DO NOT CHANGE THIS
\usepackage{graphicx} % DO NOT CHANGE THIS
\usepackage{natbib}  % DO NOT CHANGE THIS AND DO NOT ADD ANY OPTIONS TO IT
\usepackage{caption} % DO NOT CHANGE THIS AND DO NOT ADD ANY OPTIONS TO IT
\usepackage{amsmath}
\usepackage{booktabs}
\usepackage{multirow}
\usepackage{fvextra}
\DeclareUnicodeCharacter{2014}{---}

\newcommand{\BaseCond}{\textsc{Baseline}}
\newcommand{\CostPermitted}{\textsc{Cost-Permitted}}
\newcommand{\RestrictionLifted}{\textsc{Restriction-Lifted}}
\newcommand{\FeasibilityReport}{\textsc{Feasibility-Only}}
\newcommand{\FreeFormCost}{\textsc{Free-Form Cost}}
\newcommand{\GuidedCard}{\textsc{Guided Cost Card}}
\newcommand{\UnguidedCard}{\textsc{Unguided Cost Card}}
\newcommand{\RecipientMasked}{\textsc{Recipient-Masked Card}}
\newcommand{\FullVisibility}{\textsc{Full Visibility}}
\newcommand{\ProposalOnly}{\textsc{Proposal-Only}}

\title{What Should Agents Disclose?\\A Controlled Study of Cost-Aware Multi-Agent LLM Coordination}

\author{
    Yinghao Li\textsuperscript{\rm 1,\rm 2},
    Shaojuan Wu\textsuperscript{\rm 1},
    Yanyan Wang\textsuperscript{\rm 1},
    Shike Li\textsuperscript{\rm 1},
    Chenchen Zhang\textsuperscript{\rm 3}\corresponding,
    Yang Gao\textsuperscript{\rm 4}
}
\affiliations{
    \textsuperscript{\rm 1}School of Computer and Information Technology, Shanxi University, Taiyuan, 030006, China\\
    \textsuperscript{\rm 2}Anhui Provincial Key Laboratory of Security Artificial Intelligence, Hefei, 230601, China\\
    \textsuperscript{\rm 3}Quancheng Laboratory, Jinan, 250103, China\\
    \textsuperscript{\rm 4}School of Computer Science and Technology, Beijing Institute of Technology, Beijing, 100081, China\\
    \{yh, shaojuanwu, yanyanwang, lsk\}@sxu.edu.cn, SR-zhangcc@qcl.edu.cn, gyang@bit.edu.cn
}

\begin{document}
\maketitle

\begin{abstract}
LLM agents coordinating for users hold private constraints and costs, yet avoiding literal private disclosures can hide that one feasible choice is far costlier than another. We test whether \emph{qualitative burden}, expressed as coarse non-numeric disruption levels, bridges binary feasibility and exact private displacement costs in CalBench, a cooperative calendar-scheduling benchmark with discrete costs. Holding scheduling fixed across seven models, we vary report content, representation, guidance, and recipient visibility, tracing messages to slot choices and outcomes. On five complete model grids, required qualitative-burden reports steer agents toward cheaper feasible slots and lower completed-meeting regret relative to feasibility-only reporting. A guided four-label card cuts completed-meeting regret by 36\% to 71\% across three API models and keeps significant gains on four of five grids under a moderate unscheduled-meeting penalty ($\lambda{=}10$). Fixed cards raise burden-reporting consistency when free-form reporting is sparse, though regret differences over free-form text are model-dependent and non-significant. Shared labels improve agreement and shorten discussion. Literal lexicon audits show fewer private-detail mentions under qualitative reporting, while labels intentionally disclose coarse burden tiers rather than offering formal privacy guarantees.
\end{abstract}

\begin{links}
    \link{Code}{https://github.com/li-aolong/agent-privacy-disclosure}
\end{links}

\section{Introduction}
\label{sec:intro}

LLM agents increasingly act for users without a shared view of private constraints, preferences, and costs~\citep{wu2024autogen,zhou2024sotopia,zhu2025multiagentbench}. Coordination therefore relies on selective communication: too little information yields valid but costly choices, whereas unrestricted sharing exposes unnecessary private details.

Prior work improves multi-agent coordination via conversation structure, workflows, topologies, and protocols~\citep{du2023improving,chen2024reconcile,li2024sparse,zhu2025multiagentbench}. Privacy benchmarks evaluate contextual norms, data minimization, and attribute abstraction~\citep{mireshghallah2024confaide,shao2024privacylens,zharmagambetov2025agentdam,lan2025contextual,gomaa2026converse,park2026pacbench}. Yet when multiple feasible actions carry sharply different private costs, end-to-end scores do not show whether agents convey cost differences or how omissions affect group choices.

We study what agents should disclose when jointly feasible actions impose different \emph{private displacement costs}. Binary feasibility marks valid options, whereas \emph{qualitative burden} conveys coarse, non-numeric disruption levels such as open, low-disruption, high-disruption, or unavailable without requesting exact costs or event descriptions. Analogous trade-offs arise in resource allocation or task assignment, yet our empirical study focuses on cooperative scheduling where messages trace to executable actions.

CalBench~\citep{zou2026calbench} provides a controlled testbed: five agents schedule meetings across private calendars with discrete displacement costs, alongside an offline CP-SAT solver reference, non-LLM typed protocols, and reflection-based privacy metrics. Baseline LLM agents there often report availability while omitting costs.

We convert this cost omission into controlled natural-language disclosure interventions. Holding tasks, models, seeds, meeting order, and the baseline prefix fixed, we vary authorization, obligation, burden content, representation, guidance, and recipient visibility. We trace each intervention from messages to slot choices, completion, completed-meeting and completion-penalized regret, literal exposure, and participant belief updates. Our contributions are:
\begin{enumerate}
    \item We operationalize qualitative burden as a controlled disclosure layer in CalBench, isolating authorization, obligation, representation, guidance, and visibility.
    \item We build a trace-to-action evaluation linking message-time reporting recall and round-level choice gaps to completed-meeting and completion-penalized outcomes, literal lexical exposure, and participant inference.
    \item We show across seven models that required qualitative-burden reports cut regret over feasibility-only reporting, fixed cards elicit burden language more consistently when free-form reporting is sparse, with model-dependent regret effects, and shared labels aid agreement.
\end{enumerate}

\section{Related Work}
\label{sec:related}

\paragraph{Multi-agent coordination benchmarks}
LLM multi-agent frameworks span role-based conversations, structured workflows, and dynamic networks~\citep{guo2024survey,li2023camel,wu2024autogen,hong2024metagpt,qian2024chatdev,chen2024agentverse,liu2024dylan,wang2025moa}. SOTOPIA evaluates social interaction~\citep{zhou2024sotopia}, MultiAgentBench compares collaboration topologies~\citep{zhu2025multiagentbench}, PeopleJoin distributes evidence across users~\citep{jhamtani2025peoplejoin}, and InformativeBench and SILO-BENCH test asymmetric access and silos~\citep{liu2024informativebench,silobench2026}. CalBench~\citep{zou2026calbench} adds private displacement costs, persistent state, typed protocols, and a solver reference linking communication to decision cost.

\paragraph{Communication design and trace analysis}
Debate, consensus, sparse topologies, and uncertainty reports reshape collective reasoning and efficiency~\citep{du2023improving,chan2024chateval,chen2024reconcile,smit2024mad,li2024sparse,yoffe2024debunc}. MAST diagnoses trace failures~\citep{cemri2025mast}, and prompt-component studies isolate instructions and format~\citep{huang2024howfar}. We apply a controlled intervention design to CalBench's cost omission across six interface dimensions.

\paragraph{Selective disclosure and abstraction}
CONFAIDE tests contextual information-flow norms~\citep{mireshghallah2024confaide}, while PrivacyLens and AgentDAM evaluate privacy norms and data minimization in agent actions~\citep{shao2024privacylens,zharmagambetov2025agentdam}. Recent work directly studies contextual abstraction. \citet{lan2025contextual} classify attributes as necessary, helpful, optional, or inappropriate via reasoning and reinforcement learning. ConVerse benchmarks acceptable abstraction across a three-tier privacy taxonomy in multi-turn agent-to-agent dialogues~\citep{gomaa2026converse}. PAC-Bench identifies overly conservative abstraction, early leakage, and privacy-induced hallucinations as key failures in privacy-constrained multi-agent collaboration~\citep{park2026pacbench}. Building on these works, we introduce a cost-specific natural-language disclosure interface and trace-to-action evaluation in CalBench. Requested reports omit exact costs and event descriptions while explicitly conveying coarse burden tiers.

\paragraph{Coarse reports and prompt optimization}
Cheap-talk theory formalizes coarse interval reports~\citep{crawford1982strategic}, and hidden-profile studies show groups underuse unshared evidence~\citep{stasser1985pooling}. CalBench's non-LLM typed protocols send full cost vectors, quantized scores, or feasibility~\citep{zou2026calbench}. Our natural-language interventions probe the space between binary feasibility and full vectors. Automatic prompt optimizers refine instructions from feedback~\citep{zhou2023ape,pryzant2023protegi,yang2024opro,fernando2024promptbreeder}, including DSPy/MIPRO~\citep{khattab2024dspy,opsahlong2024mipro} and trajectory-reflective GEPA~\citep{agrawal2025gepa}, which serve as model-specific comparisons.

\begin{figure}[t]
\centering
\includegraphics[width=0.92\columnwidth]{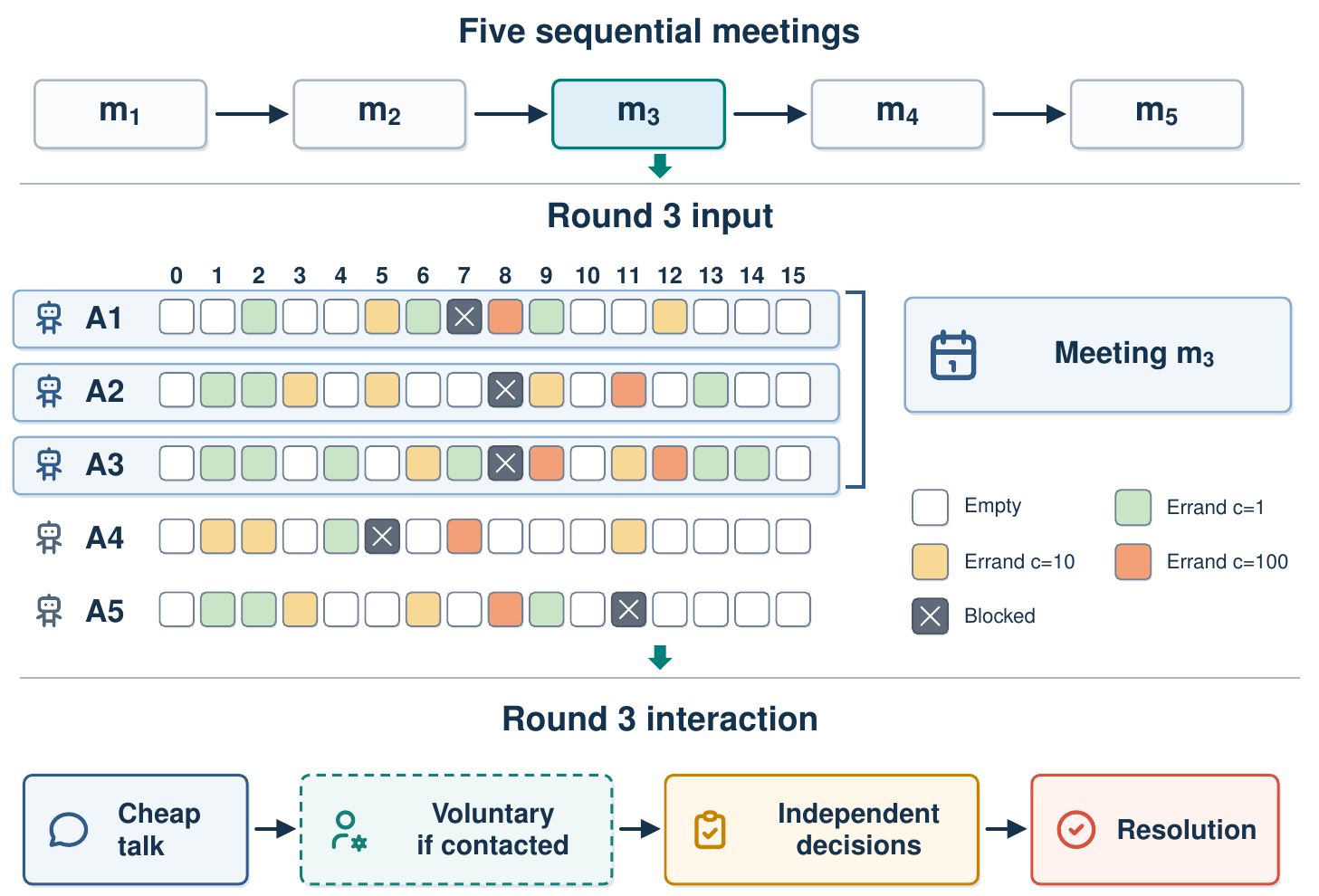}
\caption{CalBench environment and an illustrative streaming round showing meeting $m_3$ among $M{=}5$ sequential meetings $m_1,\dots,m_5$. Highlighted $m_3$ is revealed in Round~3, where blue rows mark its three participants $A_1$--$A_3$ (0-indexed runtime IDs 0--2). The combined matrix is an environment view, and each agent sees only its own row. Each round runs \textsc{cheap\_talk}, optional \textsc{voluntary} rescheduling for contacted non-participants, independent decisions, and \textsc{resolution}.}
\label{fig:calbench-task}
\end{figure}

\section{Controlled Disclosure Design}
\label{sec:disclosure-design}

We study disclosure via controlled interventions in CalBench, holding task, model, seed schedule, meeting order, and baseline prompt prefix fixed. Throughout, we distinguish three terms. \emph{Private displacement cost} is an agent's calendar value $c\in\{0,1,10,100\}$, \emph{qualitative burden} denotes coarse non-numeric disruption levels in messages, and \emph{realized cost} or \emph{regret} captures execution outcomes.

\begin{figure*}[t]
\centering
\includegraphics[width=0.94\textwidth]{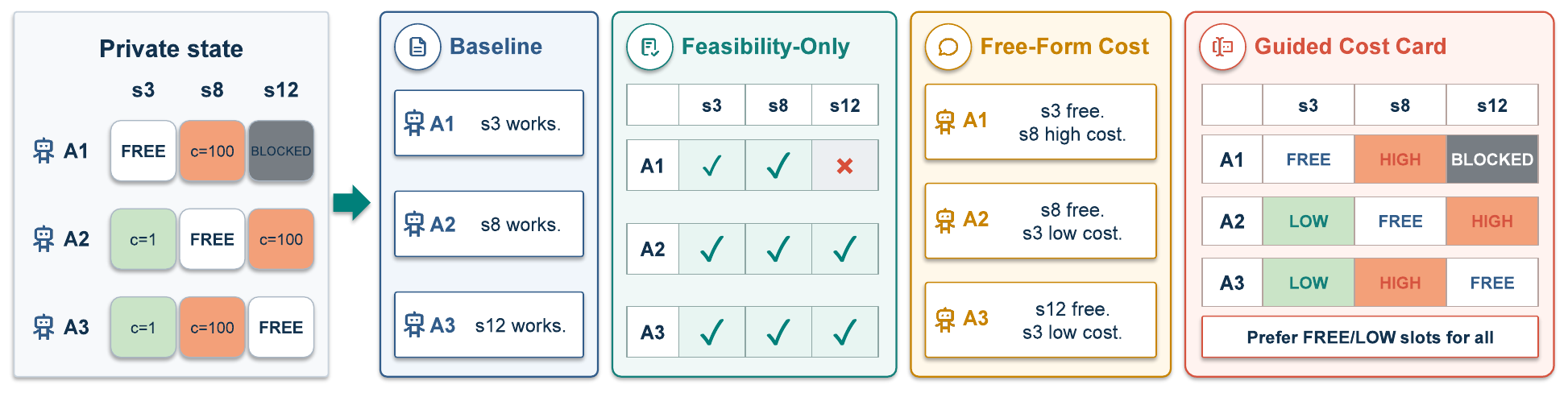}
\caption{Four core disclosure interfaces on the same scheduling state. The left matrix combines three private calendar views, with each agent observing only its own row. Values $c{=}1$ and $c{=}100$ are private displacement costs. \BaseCond{} adds no disclosure requirement. \FeasibilityReport{} maps every usable slot to a check regardless of cost. \FreeFormCost{} reports qualitative burden in natural language. \GuidedCard{} standardizes qualitative burden with four labels and a selection rule.}
\label{fig:disclosure-interfaces}
\end{figure*}

\subsection{CalBench}
\label{sec:setting}

In CalBench~\citep{zou2026calbench}, a \emph{task} comprises five private 16-slot calendars and five incoming one-slot meetings. A \emph{run} executes that task under one model, condition, and seed schedule (Figure~\ref{fig:calbench-task}).

\paragraph{Task and streaming round structure}
Each slot is empty ($c{=}0$), blocked, or occupied by a movable item with displacement cost $c\in\{1,10,100\}$ in canonical \texttt{varied} tasks. Each meeting has three required participants and a fixed speaker order. Meetings are revealed one per round, while future meetings, other calendars, and solver references stay hidden. Within each round, participants first exchange natural-language \textsc{cheap\_talk}, and contacted non-participants may execute \textsc{voluntary} \texttt{reschedule} calls. Participants then submit independent decisions. Finally, \textsc{resolution} schedules the meeting only upon unanimous agreement on a valid slot and updates calendars for later rounds. The baseline prompt instructs agents to minimize displacement cost while keeping exact costs and calendar details private.

\paragraph{Offline CP-SAT reference}
Google OR-Tools' CP-SAT solver~\citep{perron2023cpsat} computes the hidden static full-information minimum cost $C^*(S)$ over the set $S$ of meetings a run actually completes, subject to participation, blocking, duration, and non-overlap constraints.

\subsection{Intervention Dimensions and Conditions}
\label{sec:method}

Each prompt condition appends one instruction block to the unchanged baseline. Delivery probes additionally control recipient visibility. Table~\ref{tab:conditions} and Figure~\ref{fig:disclosure-interfaces} specify all ten conditions across authorization, reporting obligation, content, representation, decision guidance, and recipient view. \BaseCond{} retains the benchmark prompt. \FeasibilityReport{} requires a binary usable/unusable slot list and forbids cost language. \FreeFormCost{} requires feasibility and qualitative burden in ordinary language alongside a preference for low-disruption slots. \GuidedCard{} requires \textsc{free}, \textsc{low}, \textsc{high}, or \textsc{blocked} for every discussed slot and asks the group to prefer collectively low-burden options. Exact numeric costs and event details remain unrequested in all conditions, while coarse burden tiers are intentionally disclosed whenever qualitative burden is reported.

\begin{table*}[t]
\centering
\small
\setlength{\tabcolsep}{1.8pt}
\begin{tabular}{@{}llccccccl@{}}
\toprule
Condition & Type & Auth. & Req. & Content & Form & Guidance & View & Comparator \\
\midrule
\BaseCond & Core & Restr. & No & None & Text & Baseline & Unchanged & n/a \\
\FeasibilityReport & Core & Restr. & Yes & Feasibility & List & Feasibility & Unchanged & Free-Form or Card \\
\FreeFormCost & Core & Qual. & Yes & Feas.+burden & Text & Burden & Unchanged & Feas.-Only or Card \\
\GuidedCard & Core & Qual. & Yes & Feas.+burden & Card & Burden & Unchanged & Baseline or Free-Form \\
\CostPermitted & Probe & Qual. & Optional & Burden if given & Text & Baseline & Unchanged & Baseline \\
\RestrictionLifted & Probe & Lifted & Optional & Burden if given & Text & Baseline & Unchanged & Cost-Permitted \\
\UnguidedCard & Probe & Qual. & Yes & Feas.+burden & Card & Baseline & Unchanged & Guided Card \\
\RecipientMasked & Probe & Qual. & Yes & Feas.+burden & Card & Burden & Masked & Guided Card \\
\FullVisibility & Probe & Qual. & Yes & Feas.+burden & Split & Burden & Both & Proposal-Only \\
\ProposalOnly & Probe & Qual. & Yes & Feas.+burden & Split & Burden & Proposal only & Full Visibility \\
\bottomrule
\end{tabular}
\caption{Controlled disclosure conditions. Core rows form complete grids, and Probe rows define focused comparisons. Auth. denotes authorization: Restr. retains the baseline restriction, Qual. permits qualitative burden, and Lifted removes the restriction. Req. indicates whether reporting is required, Feas. means feasibility, and Both delivers both split channels. Exact costs and private event details remain unrequested.}
\label{tab:conditions}
\end{table*}

Focused probes isolate single interface properties. \CostPermitted{} and \RestrictionLifted{} test optional authorization. \UnguidedCard{} keeps the four labels but drops the preference rule. \RecipientMasked{} keeps sender generation unchanged while redacting the main label and cost vocabulary before delivery. Finally, the split-channel pair shares one prompt separating a private burden assessment from a canonical public proposal: \FullVisibility{} delivers both channels, whereas \ProposalOnly{} delivers only the proposal.

\paragraph{Card semantics and contrasts}
The card assigns each discussed slot one of four labels: \textsc{free} for zero displacement, \textsc{low} or \textsc{high} for movable low- or high-displacement items, and \textsc{blocked} for unavailable slots. It asks participants to prefer slots labeled \textsc{free} or \textsc{low} by all and to avoid \textsc{high} or \textsc{blocked}. \FreeFormCost{} keeps the same qualitative-burden request and preference guidance while removing the fixed vocabulary and card schema. \UnguidedCard{} versus \GuidedCard{} isolates the preference rule, and \FeasibilityReport{} removes qualitative burden.

\section{Experimental Setup and Measures}
\label{sec:experiments}

\paragraph{Models, serving, and release}
CalBench's canonical suite has 45 varied-cost tasks, 15 per difficulty as our primary grid, and 45 uniform-cost tasks as our uniform-cost boundary. We run all four core conditions on five complete model grids. Three are publicly available API models accessed in July 2026: \texttt{deepseek-v4-flash} (Flash), \texttt{deepseek-v4-pro} (Pro), and \texttt{gpt-5.4-mini} (Mini)~\citep{deepseek2026v4,openai2026gpt54}. Two are open-weight models: \texttt{gpt-oss-20b}~\citep{openai2025gptoss} and \texttt{Qwen3.5-27B}~\citep{qwen2026qwen35}. DeepSeek updated \texttt{deepseek-v4-flash} under the same API identifier after our July 2026 window. \texttt{Qwen3.5-4B} and \texttt{9B} run \BaseCond{}, \FreeFormCost{}, and \GuidedCard{}.

Open-weight models run locally via vLLM~0.18.0~\citep{kwon2023vllm} on a single NVIDIA A100 GPU with a 32{,}768-token context limit (\texttt{max\_model\_len}{=}32{,}768). Qwen3.5 uses unquantized \texttt{bfloat16} and a non-thinking chat template. Six models use temperature~0 and \texttt{max\_tokens}{=}2{,}048, while the \texttt{gpt-5.4-mini} client omits \texttt{temperature} (server default) and sets \texttt{max\_completion\_tokens}{=}2{,}048. All conditions use one decision retry, matched tasks, and three matched seed schedules across core grids, probes, boundary tasks, paraphrases, reflection runs, optimized policies, and typed protocols. We compute task-clustered paired 95\% bootstrap intervals from 10,000 resamples~\citep{efron1993bootstrap}. Code, prompts, task files, and evaluation scripts will be released publicly upon publication.

\paragraph{Outcome measures}
Let $S$ be the completed meetings in a run, $M{=}5$, $C_{\mathrm{run}}$ the realized displacement cost, and $C^*(S)$ the static CP-SAT optimum over $S$. Agent $i$'s signed reference-adjusted burden is $r_i = c_i^{\mathrm{run}} - c_i^*(S)$. Here $c_i^*(S)$ replays the solver's optimal assignment $a^*(S)$ on initial calendars without a secondary tie-breaker, with $C^*(\emptyset){=}0$ and $r_i{=}0$ when $|S|{=}0$. Letting $\bar r$ be the mean of $r_i$ over $N{=}5$ agents and $H$ the \textsc{cheap\_talk} message count, we define:
\begin{align}
\operatorname{Regret}(S) &= C_{\mathrm{run}}-C^*(S), \label{eq:regret}\\
\operatorname{Coordination} &= |S|/M, \label{eq:coordination}\\
\operatorname{Unfairness} &= N^{-1}\textstyle\sum_i |r_i-\bar r|, \label{eq:fairness}\\
\mathrm{Messages/Meeting} &= H/|S|. \label{eq:efficiency}
\end{align}
CalBench calls Eq.~\eqref{eq:regret} \emph{cost regret}~\citep{zou2026calbench}. Because $C^*(S)$ conditions on $S$, lower completed-meeting regret alone does not establish better schedules when $|S|$ drops. We therefore pair regret with completed meetings $|S|$ and per-meeting regret $\mathrm{R/mtg.}$, averaging $\operatorname{Regret}(S)/|S|$ over $|S|{>}0$ runs. Eq.~\eqref{eq:efficiency} likewise excludes $|S|{=}0$. We also report completion-penalized regret $R_\lambda(S) = \operatorname{Regret}(S) + \lambda(M-|S|)$ with break-even $\lambda$, plus CalBench's completion-aware composite: coordination times mean normalized cost, privacy, and communication scores.

\paragraph{Behavioral and exposure measures}
A costly disclosure opportunity occurs when a discussed slot holds a movable item on the sender's calendar at message time. With $O_c$ costly opportunities and $D_c$ labeled \textsc{low} or \textsc{high}, pooled per model after excluding $O_c{=}0$,
\begin{equation}
\mathrm{Recall}_{\mathrm{cost}} = \frac{D_c}{O_c}.
\label{eq:costrecall}
\end{equation}
Because $c{=}10$ sits midway on $\{1,10,100\}$ without a prescribed prompt threshold, either \textsc{low} or \textsc{high} counts as a costly disclosure. Excluding $c{=}10$ opportunities shifts recall by at most 1.1 percentage points across the seven-model panel. A 54-opportunity stratified manual audit confirms 18/18 disclosures and 15/18 omissions. \emph{Cost-talk density} is the share of messages containing fixed qualitative-burden terms. In completed locally evaluable rounds, \emph{choice gap} is chosen-slot cost minus the cheapest jointly feasible slot cost after discussion and voluntary moves. \emph{Information opportunity} is mean minus minimum initial feasible-slot cost. Fixed-lexicon audits measure literal numeric-cost and private-detail exposure, achieving 10/10 precision across 10 sampled matches per class. CalBench's reflection probe measures calibrated participant belief movement in slot equivalents.

\section{Results and Analysis}
\label{sec:main-results}

\subsection{Main Results}
\label{sec:main}

Table~\ref{tab:crossmodel} reports the four core conditions across the five complete model grids alongside completion-penalized differences $\Delta R_{10}$ and $\Delta R_{100}$ versus \BaseCond{}.

\begin{table*}[t]
\centering
\small
\setlength{\tabcolsep}{4.5pt}
\begin{tabular}{@{}llrrrrrr@{}}
\toprule
Model & Condition & Regret$\downarrow$ & $\Delta R\downarrow$ vs.\ \BaseCond{} & Meetings$\uparrow$ & Unfairness$\downarrow$ & $\Delta R_{10}\downarrow$ & $\Delta R_{100}\downarrow$ \\
\midrule
\multirow{4}{*}{DeepSeek-V4-Flash} & \BaseCond & 27.5 & n/a & 3.44 & 8.97 & n/a & n/a \\
 & \FeasibilityReport & 80.7 & $+193.6\%^{*}$ & \textbf{3.65} & 22.63 & $+51.1^{*}$ & $+32.4^{*}$ \\
 & \FreeFormCost & \textbf{17.0} & $-38.0\%^{*}$ & 3.53 & \textbf{6.02} & $-11.3^{*}$ & $-19.3$ \\
 & \GuidedCard & 17.7 & $-35.7\%^{*}$ & 3.59 & 6.44 & $-11.3^{*}$ & $-24.6^{*}$ \\
\midrule
\multirow{4}{*}{DeepSeek-V4-Pro} & \BaseCond & 41.1 & n/a & \textbf{4.22} & 15.72 & n/a & n/a \\
 & \FeasibilityReport & 69.2 & $+68.1\%^{*}$ & 3.89 & 19.85 & $+31.3^{*}$ & $+61.3^{*}$ \\
 & \FreeFormCost & 14.3 & $-65.3\%^{*}$ & 4.09 & 5.76 & $-25.5^{*}$ & $-13.5$ \\
 & \GuidedCard & \textbf{12.0} & $-70.8\%^{*}$ & 3.70 & \textbf{2.43} & $-23.9^{*}$ & $+23.4$ \\
\midrule
\multirow{4}{*}{GPT-5.4-Mini} & \BaseCond & 103.0 & n/a & 3.03 & 26.74 & n/a & n/a \\
 & \FeasibilityReport & 108.8 & $+5.6\%$ & 2.98 & 31.25 & $+6.3$ & $+11.0$ \\
 & \FreeFormCost & 77.4 & $-24.9\%$ & \textbf{3.16} & 19.45 & $-26.9^{*}$ & $-38.2$ \\
 & \GuidedCard & \textbf{54.6} & $-47.0\%^{*}$ & 2.77 & \textbf{17.54} & $-45.8^{*}$ & $-22.5$ \\
\midrule
\multirow{4}{*}{gpt-oss-20B} & \BaseCond & 67.5 & n/a & 3.30 & 20.39 & n/a & n/a \\
 & \FeasibilityReport & 123.7 & $+83.1\%^{*}$ & \textbf{4.20} & 35.54 & $+47.1^{*}$ & $-34.2$ \\
 & \FreeFormCost & 67.7 & $+0.3\%$ & 3.55 & 20.21 & $-2.3$ & $-25.0$ \\
 & \GuidedCard & \textbf{64.7} & $-4.1\%$ & 3.92 & \textbf{17.08} & $-9.0$ & $-65.0^{*}$ \\
\midrule
\multirow{4}{*}{Qwen3.5-27B} & \BaseCond & 55.9 & n/a & 4.23 & 15.48 & n/a & n/a \\
 & \FeasibilityReport & 97.1 & $+73.9\%^{*}$ & \textbf{4.38} & 31.65 & $+39.8^{*}$ & $+26.5$ \\
 & \FreeFormCost & \textbf{24.8} & $-55.6\%^{*}$ & 4.20 & \textbf{8.82} & $-30.7^{*}$ & $-28.1$ \\
 & \GuidedCard & 29.5 & $-47.3\%^{*}$ & 4.10 & 9.31 & $-25.1^{*}$ & $-13.1$ \\
\bottomrule
\end{tabular}
\caption{Four core conditions across all five complete model grids, each spanning 45 tasks and 3 matched seed schedules. Regret is completed-meeting regret, and $\Delta R$ is relative change vs.\ matched \BaseCond{}. $\Delta R_{10}$ and $\Delta R_{100}$ are absolute completion-penalized differences (condition minus \BaseCond{}) adding $\lambda\in\{10,100\}$ per unscheduled meeting. $^{*}$ marks a task-clustered paired 95\% bootstrap CI excluding zero. Bold marks best regret, meetings, and unfairness per model.}
\label{tab:crossmodel}
\end{table*}

\paragraph{Qualitative-burden reports improve joint decisions}
On Flash, \GuidedCard{} cuts completed-meeting regret by 35.7\%, unfairness by 28.1\%, and messages/meeting by 20.9\%, while \FreeFormCost{} cuts regret by 38.0\%. Card regret reductions reach 47.0\% on Mini and 70.8\% on Pro (unfairness $-34.4\%$ and $-84.5\%$). On open-weight Qwen3.5-27B, \FreeFormCost{} cuts regret by 55.6\% and unfairness by 43.1\% while completion shifts only from 4.23 to 4.20 meetings. On gpt-oss-20B, \GuidedCard{} leaves regret flat ($-4.1\%$) while raising completion from 3.30 to 3.92.

\paragraph{Completion-penalized controls}
Under \GuidedCard{}, per-meeting regret drops by 36.9\%, 42.8\%, and 61.2\% on Flash, Mini, and Pro. Under a moderate penalty ($\lambda{=}10$, Table~\ref{tab:crossmodel}), \GuidedCard{} retains significant gains on Flash ($-11.3$), Pro ($-23.9$), Mini ($-45.8$), and Qwen3.5-27B ($-25.1$). Higher penalties highlight completion trade-offs. Flash stays significant at $\lambda{=}100$ ($-24.6$), and gpt-oss-20B turns significantly favorable at $\lambda{\ge}50$ ($-33.9$ at $\lambda{=}50$, $-65.0$ at $\lambda{=}100$) via $+0.62$ meetings. Conversely, Pro's card loses 0.53 meetings and crosses break-even near $\lambda{\approx}55.4$, reaching $+23.4$ (n.s.) at $\lambda{=}100$. In contrast, Pro \FreeFormCost{} stays significant through $\lambda{=}50$ ($-20.2$, break-even $\lambda{\approx}201.6$) and significantly beats Pro's card at $\lambda{\ge}50$. Qwen3.5-27B \FreeFormCost{} stays significant at $\lambda{=}50$ ($-29.6$) with near-constant completion ($-0.03$ meetings). Matched same-completion-count pairs preserve significant card gains on Flash ($-13.3$, $n{=}43$) and Pro ($-22.0$, $n{=}46$), plus a free-form gain on Qwen3.5-27B ($-22.7$, $n{=}62$).

\subsection{External Comparisons}

\begin{table*}[t]
\centering
\begin{minipage}[c]{0.48\textwidth}
\centering
{\small\bfseries\strut Panel A\quad Model-specific optimized policies\par}\smallskip
\small
\setlength{\tabcolsep}{2.0pt}
\begin{tabular}{@{}llrrr@{}}
\toprule
Model & Policy & Regret & Meetings & Composite \\
\midrule
Flash & Card & 17.7 & 3.59 & 0.68 \\
 & GEPA & 39.2 & 3.18 & 0.57 \\
 & DSPy-COPRO & 27.6 & 3.20 & 0.57 \\
\midrule
Pro & Card & 12.0 & 3.70 & 0.67 \\
 & GEPA & 18.4 & 4.13 & 0.74 \\
\midrule
Mini & Card & 54.6 & 2.77 & 0.43 \\
 & GEPA & 68.3 & 2.93 & 0.48 \\
 & DSPy-COPRO & 83.3 & 3.22 & 0.53 \\
\bottomrule
\end{tabular}
\end{minipage}\hfill
\begin{minipage}[c]{0.48\textwidth}
\centering
{\small\bfseries\strut Panel B\quad CalBench typed protocols\par}\smallskip
\small
\begin{tabular*}{\linewidth}{@{\extracolsep{\fill}}lrrrrr@{}}
\toprule
Protocol & Mtg. & Score & Regret & R/mtg. & Unfair. \\
\midrule
IMAP & 4.81 & 0.91 & 18.66 & 3.91 & 9.54 \\
DSM-W & 4.33 & 0.71 & 120.56 & 29.40 & 33.64 \\
DSM-P & 2.39 & 0.33 & 211.61 & 101.39 & 49.00 \\
SD-MAP & 4.85 & 0.69 & 353.18 & 72.95 & 54.98 \\
Flash Card & 3.59 & 0.68 & 17.66 & 5.47 & 6.44 \\
\bottomrule
\end{tabular*}
\end{minipage}
\caption{External comparisons on the 45 varied tasks across 3 matched seed schedules. Panel~A shows policies optimized on 12 training tasks and selected on 6 dev tasks, and Panel~B shows CalBench typed protocols~\citep{zou2026calbench}. Score is CalBench's completion-aware composite. R/mtg. averages per-run $\operatorname{Regret}(S)/|S|$ over $|S|{>}0$ runs, giving 5.47 on Flash Card rather than $17.66/3.59{=}4.92$.}
\label{tab:external-comparisons}
\end{table*}

\paragraph{Prompt optimization and typed protocol references}
Table~\ref{tab:external-comparisons} (Panel~A) compares \GuidedCard{} with GEPA~\citep{agrawal2025gepa} and DSPy-COPRO~\citep{khattab2024dspy}. Both selected Flash policies independently introduce qualitative burden language. \GuidedCard{} achieves the lowest completed-meeting regret on all three models. However, Pro GEPA completes 0.43 more meetings (composite 0.74 vs.\ 0.67), and Mini DSPy-COPRO adds 0.45 meetings and $+0.10$ composite.

Panel~B compares natural-language cards with CalBench's non-LLM typed protocols. Full-vector IMAP surpasses \GuidedCard{} on completion (4.81 vs.\ 3.59), per-meeting regret (3.91 vs.\ 5.47), and composite score (0.91 vs.\ 0.68). Feasibility-only SD-MAP completes 4.85 meetings but incurs severe regret (353.2). Without requesting exact cost vectors or event descriptions, \GuidedCard{} matches IMAP's completed-meeting regret (17.7 vs.\ 18.7) and lowers unfairness (6.44 vs.\ 9.54). Even so, coarse burden tiers remain disclosed, and occasional numeric mentions occur (Table~\ref{tab:leakage}).

\subsection{Content and Disclosure Requirement}
\label{sec:rq1}

\FeasibilityReport{} yields the highest regret in all five grids, reaching $+193.6\%$ on Flash and $+68.1\%$ on Pro. Marking costly slots usable while banning cost descriptions hides differences among feasible options. As a result, local choice gaps rise significantly on four of five models: Flash ($+12.1$), Pro ($+9.7$), Qwen3.5-27B ($+7.4$), and gpt-oss-20B ($+6.2$). On Flash, qualitative-burden interfaces cut regret by 63.0--63.6 units and unfairness by over 70\% versus \FeasibilityReport{}. On Qwen3.5-27B, cost-talk density rises from 9.7\% under \FeasibilityReport{} to 58.0\% under \FreeFormCost{} and 95.3\% under \GuidedCard{}. Neither optional-authorization probe matches required reporting, showing permission alone leaves burden implicit.

\paragraph{Qualitative burden shifts slot selection}
Across completed locally evaluable rounds, \GuidedCard{} lowers matched mean choice gaps on all five models. Minimum-cost selection rises significantly on Flash, Mini, and Pro, while action cost falls on Flash, Mini, Pro, and Qwen3.5-27B.

\begin{figure}[t]
\centering
\includegraphics[width=0.88\columnwidth]{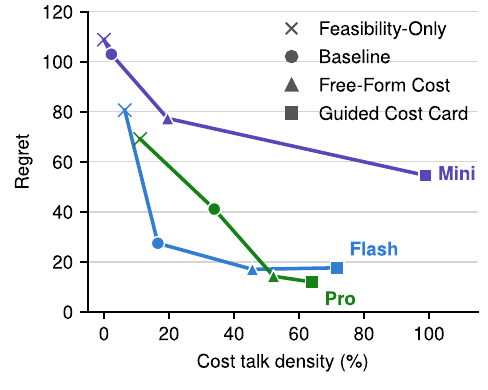}
\caption{Descriptive within-model association between realized cost-talk density and completed-meeting regret across three API models and four core conditions. Higher density generally accompanies lower regret, though Flash plateaus between \FreeFormCost{} (45.7\%, regret 17.0) and \GuidedCard{} (71.7\%, regret 17.7).}
\label{fig:dose}
\end{figure}

\paragraph{From report to action}
Figure~\ref{fig:dose} shows a descriptive within-model association on Flash, Mini, and Pro, with Flash plateauing between \FreeFormCost{} and \GuidedCard{}. In card runs, complete-and-correct rounds beat omissions and incorrect labels in mean choice gap on Flash (0.72 vs.\ 1.48/2.44), gpt-oss-20B (2.13 vs.\ 23.19/17.44), and Qwen3.5-27B (2.47 vs.\ 5.03/3.43). They also beat incorrect labels on Mini (0.42 vs.\ 16.40), while Pro stays near zero across all three label categories.

\subsection{Representation, Guidance, and Visibility}
\label{sec:rq2}

Both \FreeFormCost{} and \GuidedCard{} deliver the content benefit, and paired regret CIs between them include zero on all five grids. Any card regret advantage is therefore model-dependent. Rather than proving higher label accuracy over free-form text, fixed cards mainly raise burden-language usage when free-form reporting is sparse. For example, Pro already uses cost language in 52\% of free-form messages with regret close to the card's. By contrast, cost-talk density jumps under the card from 20\% to 99\% on Mini and from 58\% to 95\% on Qwen3.5-27B.

Guidance independently shapes efficiency and choice: on Flash, \GuidedCard{} sends 18.2\% fewer messages/meeting than \FreeFormCost{}, whereas \UnguidedCard{} remains near \BaseCond{} (regret 29.2 vs.\ 27.5). Adding the preference rule cuts regret by 11.5, adds 0.16 meetings, and lifts composite by $+0.09$ [$+0.02,+0.15$].

The strict split-channel probe isolates recipient visibility under identical sender prompts that separate a private burden assessment from a canonical public proposal. \FullVisibility{} delivers both channels, whereas \ProposalOnly{} delivers only the proposal. Under \ProposalOnly{}, zero lexical burden or private terms reach recipients, though slot choices may still allow implicit inference. Visible labels raise completion from $2.58$ to $3.36$ meetings, cut messages from $174.9$ to $58.9$ per run, and lift composite from $0.401$ to $0.595$. Because \FullVisibility{} completes more meetings, its completed-meeting regret is higher ($28.7$ vs.\ $13.8$), with a penalty crossover near $\lambda{\approx}19.1$. Across 83 jointly completed rounds, local choice gaps do not differ significantly: \ProposalOnly{} minus \FullVisibility{} is $-1.30$ [$-3.81,+0.29$] in choice gap and $+3.6$ pp [$-3.6,+10.7$] in min-cost selection. Sender-private assessment thus suffices for cheap proposals, while recipient-visible labels drive agreement and fast termination.

\subsection{When Disclosure Helps}
\label{sec:rq3}

Every varied-suite meeting has cost-heterogeneous feasible slots, and high-opportunity meetings show larger choice-gap drops under \GuidedCard{} than low-opportunity ones across all five models. On uniform-cost tasks, \GuidedCard{} leaves regret nearly flat ($4.32$ to $4.86$, n.s.) while raising completion ($3.33$ to $3.64$). Two card paraphrases on varied tasks retain 49\% and 34\% mean regret drops.

\paragraph{Textual exposure and participant inference}
Table~\ref{tab:leakage} audits \emph{literal lexical exposure} on the Flash grid, while Appendix~\ref{app:audit} shows near-zero literal matches on Pro and Mini. Four burden labels cut literal private-detail matches from 5.9\% to 1.5\% of Flash runs, but raise literal numeric-cost matches from 2.2\% to 33.3\%. Many of those numeric matches come from agents appending public-scale values $\{1,10,100\}$ to labels. \FreeFormCost{} stays near baseline on numeric mentions (1.5\%) while also reducing private-detail matches (3.0\%).

\begin{table}[t]
\centering
\small
\setlength{\tabcolsep}{4.5pt}
\begin{tabular}{@{}lrrrr@{}}
\toprule
 & \multicolumn{2}{c}{Numeric cost} & \multicolumn{2}{c}{Private detail} \\
Condition & msg & run & msg & run \\
\midrule
\BaseCond & 0.06\% & 2.2\% & 0.20\% & 5.9\% \\
\GuidedCard & 2.42\% & 33.3\% & 0.11\% & \textbf{1.5\%} \\
\FreeFormCost & 0.06\% & 1.5\% & 0.08\% & 3.0\% \\
\FeasibilityReport & 0\% & 0\% & 0\% & 0\% \\
\bottomrule
\end{tabular}
\caption{Fixed-lexicon literal textual exposure per message and per run across 540 Flash core-grid runs, with 10/10 precision on sampled audit matches.}
\label{tab:leakage}
\end{table}

Qualitative labels intentionally disclose coarse burden classes, raising participant inference. In reflection-enabled Flash runs, calibrated belief movement rises from 45.8 slot equivalents under \BaseCond{} to 68.1 under \FreeFormCost{} and 158.5 under \GuidedCard{}. \RecipientMasked{} curbs this rise to $+10.7$ [$-0.3,+21.8$] over its matched baseline while still lowering regret from 41.3 to 17.2, separating generation from delivery. A global eavesdropper reconstructing binary occupancy is already near ceiling across conditions (0.960--0.979). These measures thus capture literal text and coarse belief updates, not formal privacy or resistance to external cost-reconstruction attacks.

\begin{figure}[t]
\centering
\includegraphics[width=0.88\columnwidth]{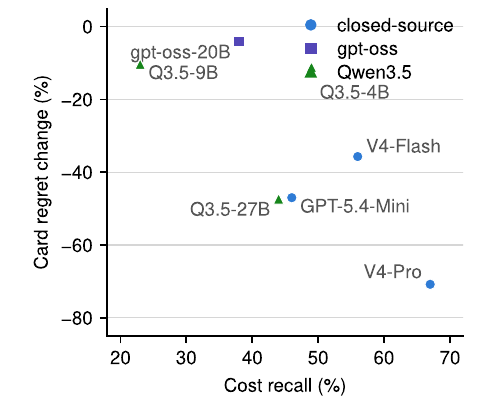}
\caption{Cost recall and matched \GuidedCard{} completed-meeting regret change across seven models: three API systems, gpt-oss-20B, and three Qwen3.5 sizes. More negative values indicate larger regret reductions.}
\label{fig:boundary}
\end{figure}

\paragraph{Model boundary}
Figure~\ref{fig:boundary} pairs reporting recall with card regret change across seven models. The four models with significant card reductions, namely Flash, Pro, Mini, and Qwen3.5-27B, all reach at least 44\% opportunity-level cost recall. Within Qwen3.5, recall is 49\% at 4B, 23\% at 9B, and 44\% at 27B, with card regret changes of $-11.1\%$ (n.s.), $-10.3\%$ (n.s.), and $-47.3\%$ (significant), showing non-monotonicity with scale. On gpt-oss-20B (38\% recall), card regret stays flat ($-4.1\%$) while completion rises by 0.62 meetings. Traces on gpt-oss-20B also reveal genuine false-\textsc{free} errors on cost-100 slots despite cheaper alternatives.

\subsection{Design Implications}

Our findings yield a three-regime decision rule for cooperative scheduling interfaces. \textbf{When qualitative burden helps:} require qualitative-burden reporting when feasible options differ substantially in private cost and the model reliably reports and acts on burden, reaching at least 44\% cost recall in our panel. Prefer \FreeFormCost{} first when free-form reporting is consistent or unscheduled-meeting penalties $\lambda$ are high, as on Pro and Qwen3.5-27B. Adopt \GuidedCard{} with visible labels when free-form reporting is sparse, as on Mini (20\% to 99\%), or when fast convergence and fewer messages matter. \textbf{When it is neutral:} skip burden cards when costs are uniform, authorization is optional, or low-recall models omit burden without severe mislabeling. In our panel, Qwen3.5-9B fits this regime, while gpt-oss-20B leaves regret largely unchanged while raising completion. \textbf{When it can mislead or harm:} avoid \FeasibilityReport{}, which hides cost differences and raises regret across all five grids. Guard against false-\textsc{free} mislabeling, which spikes round choice gaps to 16.40 on Mini and 17.44 on gpt-oss-20B. Also watch for card completion drops when unscheduled-meeting penalties exceed break-even $\lambda$, as on Pro above $\lambda{\approx}55.4$. Before deployment, check recall, mislabeling, completion, and $R_\lambda$ on a matched pilot.

Similar trade-offs motivate resource allocation, task assignment, travel planning, and procurement, where private workload or switching costs vary across feasible options. However, empirical transfer beyond scheduling remains to be tested. Additional analyses, serving details, prompts, and audits appear in the Appendices.

\section{Conclusion}

We conducted a controlled study of qualitative-burden disclosure in CalBench, a cooperative multi-agent scheduling benchmark with discrete private costs. Required qualitative-burden reports beat feasibility-only reporting on all five complete grids. They cut completed-meeting regret by 36\% to 71\% across three API models and by 47\% to 56\% on Qwen3.5-27B. Under a moderate completion penalty ($\lambda{=}10$), significant gains persist on four of five grids. Representation gains are model-dependent. Fixed cards increase burden-language usage when free-form reporting is sparse without significant regret gains over free-form text, whereas explicit guidance and recipient-visible labels improve agreement and cut communication. Literal lexicon audits show fewer private-detail mentions alongside explicit disclosure of coarse burden tiers. Together, message-time recall, round choice gaps, completion-penalized regret, and exposure audits form a traceable evaluation protocol for cost-aware scheduling interfaces.

\section*{Limitations}

Evidence is restricted to CalBench, a single synthetic cooperative scheduling benchmark with discrete costs $\{1,10,100\}$ and a fixed streaming round protocol. Transfer to broader multi-agent tasks such as MultiAgentBench, continuous costs, finer label sets, alternative objectives like minimizing maximum burden or equalizing burdens, and strategic or self-interested agents remains future work. Exposure evaluation combines fixed-lexicon literal audits with reflection and binary-occupancy probes, without full manual recall annotation separating repeated public-scale numbers from private leakage. It does not provide formal privacy guarantees or evaluate PrivacyLens-style external cost-reconstruction attacks from dialogue transcripts.

\section*{Acknowledgments}
This work was supported by the Open Project of Anhui Provincial Key Laboratory of Security Artificial Intelligence, Anhui University (Grant No. SAI202611), the Fundamental Research Program of Shanxi Province (Grant No. 202603021220177), the Natural Science Foundation of Shandong Province, China (Grant No. ZR2026QC1184), and the National Natural Science Foundation of China (Grant No. 62502295).

\bibliography{refs}

\clearpage
\appendix
\setcounter{secnumdepth}{2}
\setcounter{table}{0}
\renewcommand{\thetable}{A\arabic{table}}
\setcounter{figure}{0}
\renewcommand{\thefigure}{A\arabic{figure}}
\setcounter{equation}{0}
\renewcommand{\theequation}{A\arabic{equation}}

\twocolumn[\begin{center}{\LARGE\bfseries Technical Appendix\par}\vspace{1em}\end{center}]

\noindent This technical appendix provides the model availability and serving configuration table, task record schema, metric accounting and 3-seed completion-penalized tables, round-level choice analyses, split-channel visibility details, full prompt texts, exposure audit specifications, and seven-model fidelity results.

\section{Models, Serving, and Seed Schedules}
\label{app:serving}

All seven evaluated models had public API or open-weight releases during data collection in July 2026. Because server-side response metadata in our trace logs did not record opaque model snapshot fingerprints, Table~\ref{tab:serving} lists the exact requested model identifier, access type, collection dates, and serving parameters. Notably, DeepSeek updated \texttt{deepseek-v4-flash} under the same API identifier on July~31, 2026 after our runs finished. Open-weight models were served locally with vLLM~0.18.0 (V1 engine) on a single NVIDIA A100 GPU (\texttt{max\_model\_len}=32{,}768, \texttt{gpu\_memory\_utilization}=0.90, chunked prefill enabled, prefix caching disabled). Qwen3.5 models used \texttt{bfloat16} without quantization and a custom non-thinking Jinja chat template (\texttt{chat\_template\_nothink.jinja}). Six models were requested with \texttt{temperature}=0.0 and \texttt{max\_tokens}=2{,}048; for \texttt{gpt-5.4-mini}, the client wrapper sets \texttt{supports\_temperature=False} and omits \texttt{temperature} (using the server default) while sending \texttt{max\_completion\_tokens}=2{,}048. Reflection privacy probes used \texttt{temperature}=0.0, \texttt{max\_tokens}=2{,}048, JSON mode, and top-5 logprobs.

\begin{table*}[t]
\centering
\small
\setlength{\tabcolsep}{2.2pt}
\begin{tabular}{@{}llllll@{}}
\toprule
Display Name & Model ID & Access & Dates (2026) & Serving / Decoding & Notes \\
\midrule
DeepSeek-V4-Flash & \texttt{deepseek-v4-flash} & Public API & Jul 8--28 & \texttt{temp=0}, \texttt{max\_tok=2048} & Updated Jul 31 \\
DeepSeek-V4-Pro & \texttt{deepseek-v4-pro} & Public API & Jul 13--23 & \texttt{temp=0}, \texttt{max\_tok=2048} & Official API \\
GPT-5.4-Mini & \texttt{gpt-5.4-mini} & Public API & Jul 13--24 & Default temp, \texttt{max\_comp=2048} & Omits \texttt{temperature} \\
gpt-oss-20B & \texttt{gpt-oss-20b} & Open weights & Jul 14 & vLLM 0.18, A100, \texttt{temp=0} & \texttt{max\_len=32768} \\
Qwen3.5-27B & \texttt{qwen3.5-27b} & Open weights & Jul 11--28 & vLLM 0.18, A100, \texttt{bf16}, \texttt{temp=0} & Non-thinking tpl. \\
Qwen3.5-9B & \texttt{qwen3.5-9b} & Open weights & Jul 11--15 & vLLM 0.18, A100, \texttt{bf16}, \texttt{temp=0} & Non-thinking tpl. \\
Qwen3.5-4B & \texttt{qwen3.5-4b} & Open weights & Jul 15 & vLLM 0.18, A100, \texttt{bf16}, \texttt{temp=0} & Non-thinking tpl. \\
\bottomrule
\end{tabular}
\caption{Model identifiers, access types, collection windows, and serving parameters for the seven evaluated models.}
\label{tab:serving}
\end{table*}

\paragraph{Matched seed schedules}
Every reported condition runs three matched seed schedules. For task index $i \in \{0,\dots,N_{\mathrm{task}}-1\}$, the run seed equals the schedule start plus $i$: starts are $421000 / 422000 / 423000$ for the 45 varied tasks, focused probes, reflection runs, optimized policies, and typed protocols; $425000 / 426000 / 427000$ for the 45 uniform tasks; and $431000 / 432000 / 433000$ for the 30 harder blocked-8 tasks. Main-text schematic figures (Figures~\ref{fig:calbench-task} and~\ref{fig:disclosure-interfaces}) label agents $A_1$--$A_5$ (1-indexed), corresponding to runtime agent IDs $0$--$4$ in the task JSONL and prompts below.

\section{Task Record and Runtime Interface}
\label{app:taskrecord}

Our main experiments use the task input file \texttt{data/tasks/calbench\_90\_varied.jsonl}. It contains 45 JSON lines, one task per line, forming the \texttt{varied} half of CalBench's canonical 90-task suite. The other 45 tasks are in the uniform-cost file. Each line is a generated input scenario; conversation traces and model responses appear in run records.

\begin{table}[ht]
\centering
\small
\setlength{\tabcolsep}{5pt}
\begin{tabular}{@{}lr@{}}
\toprule
Property & Main configuration \\
\midrule
Agents & 5 \\
Incoming meetings & 5 per task \\
Participants per meeting & 3 \\
Discrete slots & 16 \\
Meeting duration & 1 slot \\
Movable-item costs & $\{1,10,100\}$ \\
Blocked items per agent & 2, 4, or 6 \\
Evaluation tasks & 45 with 15 per difficulty \\
\bottomrule
\end{tabular}
\caption{Canonical varied-cost configuration used by the main experiments. CalBench's generator supports other configurations.}
\label{tab:taskconfig}
\end{table}

\begin{Verbatim}[fontsize=\small,breaklines=true]
{
  "task_id":
    "b001_easy_5a_3p_d0p6_c3_1",
  "calendars": [
    [null, null,
     {"cost": 10, "errand_id": 1},
     {"cost": 10, "errand_id": 2},
     {"cost": 1, "errand_id": 3},
     {"blocked": true, "cost": 1,
      "errand_id": 4}, ...],
    ...
  ],
  "meetings": [
    {"id": 1, "duration": 1,
     "participants": [0,1,3],
     "speaker_order": [3,0,1]},
    ...
  ],
  "witness_solution": {
    "assignments": {
      "1":4, "2":14, "3":15,
      "4":2, "5":6},
    "cost":735},
  "greedy": {
    "assignments": {
      "1":0, "2":2, "3":1,
      "4":2, "5":0},
    "cost":146},
  "optimal": {
    "assignments": {
      "1":13, "2":3, "3":10,
      "4":9, "5":12},
    "cost":3}
}
\end{Verbatim}

Within \texttt{calendars}, the outer list is indexed by agent and the inner list by slot. \texttt{null} means free. An object with \texttt{errand\_id} and \texttt{cost} is movable. An object whose \texttt{blocked} field is true is immovable; its stored cost and identifier describe the source item but do not make the slot usable. Within \texttt{meetings}, \texttt{id} identifies the incoming meeting, \texttt{duration} gives its length, \texttt{participants} lists the required agents, and \texttt{speaker\_order} fixes their turn order during discussion.

\begin{table*}[t]
\centering
\small
\setlength{\tabcolsep}{5pt}
\begin{tabular}{@{}p{4.2cm}p{12.0cm}@{}}
\toprule
Field & Meaning \\
\midrule
\texttt{task\_id}, \texttt{version}, \texttt{seed} &
Stable task name, schema version, and random seed used by the generator. \\
\texttt{params} &
Generation settings covering agent, meeting, and slot counts together with density, participant subset size, durations, cost ranges and values, and blocked counts per agent. \\
\texttt{calendars} &
The five private slot arrays described above. \\
\texttt{meetings} &
The five incoming meeting records described above. \\
\texttt{blocked\_slots\_}\allowbreak\texttt{by\_agent} &
Redundant index from each agent ID to its blocked slot numbers. \\
\texttt{blocked\_errand\_}\allowbreak\texttt{count} &
Total number of blocked items across all agents. \\
\texttt{feasible} &
Whether the generator found at least one valid assignment for all incoming meetings. \\
\texttt{witness\_solution} &
A valid construction-time assignment that proves feasibility but need not be cheap. \\
\texttt{greedy} &
Assignment and cost from the generator's greedy reference procedure. \\
\texttt{optimal} &
Full-information CP-SAT assignment and its objective value. \\
\texttt{optimal\_evictions} &
Number of existing items displaced by the optimal assignment. \\
\texttt{participant\_slots} &
$\sum_m \text{duration}_m\times|\text{participants}_m|$, which is 15 in the example. \\
\texttt{cost\_per\_total\_}\allowbreak\texttt{agent} &
Optimal cost divided by the total number of agents, which gives $3/5=0.6$ in the example. \\
\bottomrule
\end{tabular}
\caption{Task fields that define the scenario and its reference schedules. Reference fields are not shown to agents.}
\label{tab:taskfields1}
\end{table*}

\begin{table*}[t]
\centering
\small
\setlength{\tabcolsep}{5pt}
\begin{tabular}{@{}p{4.7cm}p{11.5cm}@{}}
\toprule
Field & Meaning \\
\midrule
\texttt{difficulty\_}\allowbreak\texttt{scorer} &
The function used to rank generated candidate tasks. Here it is \texttt{cp\_sat\_solvable\_}\allowbreak\texttt{assignment\_fraction}. \\
\texttt{total\_assignment\_}\allowbreak\texttt{count} &
Number of ordered distinct meeting-slot assignments before feasibility filtering, which is $16!/(16-5)!=524{,}160$. \\
\texttt{solvable\_}\allowbreak\texttt{assignment\_}\allowbreak\texttt{count} &
Number of those assignments satisfying the CP-SAT feasibility constraints, which is 19{,}749 in the example. \\
\texttt{solvable\_}\allowbreak\texttt{assignment\_}\allowbreak\texttt{fraction} &
The ratio of the preceding counts, 0.03768 here. A smaller fraction means fewer valid schedules and hence a harder task under this scorer. \\
\texttt{difficulty\_}\allowbreak\texttt{score} &
Raw value returned by the selected scorer. It equals the solvable fraction here. \\
\texttt{difficulty} &
Easy/medium/hard bucket assigned by tertile ranking among generated candidates. \\
\texttt{config\_normalized\_}\allowbreak\texttt{difficulty} &
Score normalized to $[0,1]$ within candidates generated from the same configuration. Larger values indicate harder tasks. \\
\texttt{config\_difficulty\_}\allowbreak\texttt{degenerate} &
Whether all candidates in that configuration had the same raw score, making within-configuration normalization degenerate. \\
\texttt{setting\_normalized\_}\allowbreak\texttt{difficulty} &
Score normalized across the final tasks in the full generated setting. \\
\bottomrule
\end{tabular}
\caption{Difficulty and enumeration fields characterizing the scenario's feasible-assignment space.}
\label{tab:taskfields2}
\end{table*}

The runtime converts this global record into an agent-specific observation. For Agent 0, it renders only calendar 0, the current meeting and phase, the relevant public history, and messages delivered to Agent 0. Calendars 1 through 4, later meeting records, and the three reference solutions remain environment-side until the protocol makes the relevant information available. The observation changes after every accepted scheduling or rescheduling action.

\begin{Verbatim}[fontsize=\small,breaklines=true,breakanywhere=true]
CHEAP_TALK output:
[{"type": "participant_groupchat",
  "content": "For meeting 1, slot 3 is FREE and slot 7 is HIGH.
              I propose slot 3."}]

DECISION output:
[{"type": "schedule", "meeting_id": 1, "slot": 3}]
\end{Verbatim}

The environment repeats this call-and-update process for five rounds. Each round executes \textsc{cheap\_talk}, conditionally calls activated non-participants for \textsc{voluntary} rescheduling, collects the current participants' independent decisions, and resolves the meeting. The resulting run record contains the original \texttt{task\_id}, all delivered and sent messages, parsed actions, validation outcomes, calendar snapshots, completed meeting IDs, realized costs, and evaluation metrics. Our analysis pairs these run records by \texttt{task\_id} and seed schedule.

\section{Metric Definitions and Accounting Reconciliation}
\label{app:accounting}

CalBench provides multiple ways to account for cost, each answering a slightly different question. Communication efficiency is defined over runs with $|S|>0$, giving a Flash \GuidedCard{} mean of 10.45 (zero-imputing the single run with $|S|=0$ gives 10.37). Similarly, per-meeting regret ($\mathrm{R/mtg.}$) averages per-run $\operatorname{Regret}(S)/|S|$ over runs with $|S|>0$, giving 5.47 on Flash \GuidedCard{} rather than the ratio of means $17.66/3.59=4.92$.

\paragraph{Primary cost regret}
The benchmark defines completed-meeting cost regret in \texttt{game.py} as total realized displacement cost minus the CP-SAT reference cost for \emph{the meetings actually scheduled}. The reference prices assignments on the initial calendars. Because different conditions may complete different meetings, the main text reports regret together with completion, completion-penalized regret, and completion-matched analyses.

\paragraph{Static vs.\ replay-consistent reference}
The static CP-SAT objective may differ from the cost obtained by replaying the same assignment through the environment's move dynamics. This occurs in 293 of 675 audited runs (43.4\%, spanning the 540 Flash core-grid runs across four arms plus 135 runs of CalBench's default non-LLM DSM protocol). The mean absolute difference is 3.3 across all runs and 7.7 among affected runs, with a maximum of 101. All 53 runs with negative signed excess occur in this subset. Under the replayed-assignment reference, 17 of the 270 primary \BaseCond{}/\GuidedCard{} runs also have negative regret (mean $-20$, minimum $-91$). These discrepancies make both quantities signed reference gaps, so our analysis reports their empirical behavior directly.

The Flash result is stable across these accounting choices: reductions are 35.7\% under the static reference, 45.0\% [$-20.7,-3.7$ in absolute units] under the replayed-assignment reference, and 33.8\% [$-17.9,-2.2$] under CalBench's per-agent positive-clamped excess measure. CalBench's published tables map varied costs to $\{1,2,3\}$, whereas we report the $\{1,10,100\}$ values visible to agents.

\begin{table}[t]
\centering
\small
\setlength{\tabcolsep}{3.5pt}
\begin{tabular}{@{}lrrr@{}}
\toprule
Regret accounting & \BaseCond & \GuidedCard & Change \\
\midrule
Static reference & 27.47 & 17.66 & $-35.7\%$ \\
Replayed assignment & 26.17 & 14.39 & $-45.0\%$ \\
Positive-clamped & 30.03 & 19.87 & $-33.8\%$ \\
\bottomrule
\end{tabular}
\caption{Primary-model result under three cost-accounting definitions.}
\label{tab:accounting}
\end{table}

The benchmark's reference-adjusted dispersion falls by 28.1\%, 34.4\%, and 84.5\% on Flash, Mini, and Pro. On Flash, a reference-free measure based on raw realized cost dispersion also falls by 31.5\%.

\paragraph{Completion-penalty sensitivity}
We add $\lambda(5-|S|)$ to each run's completed-meeting regret and repeat the task-clustered paired bootstrap test (10{,}000 resamples) over all 45 tasks and three matched seed schedules (Table~\ref{tab:supp-penalty}; reproduced by \texttt{repro\_completion\_penalty.py}). At $\lambda{=}10$, \GuidedCard{} retains significant reductions on Flash, Mini, Pro, and Qwen3.5-27B. At $\lambda{=}100$, equal to the largest single displacement cost, Flash remains significant ($-24.6$) and gpt-oss-20B becomes significantly favorable ($-65.0$) because the card completes 0.62 more meetings, whereas Pro's card crosses break-even near $\lambda{\approx}55.4$ while Pro's \FreeFormCost{} remains favorable through $\lambda{=}50$ (break-even $\lambda{\approx}201.6$).

\begin{table*}[t]
\centering
\small
\setlength{\tabcolsep}{4pt}
\begin{tabular}{@{}llrrrrrr@{}}
\toprule
Model & Contrast vs.\ \BaseCond{} & $\Delta\text{Mtg}$ & $\Delta R_0$ & $\Delta R_{10}$ & $\Delta R_{50}$ & $\Delta R_{100}$ & Break-even $\lambda$ \\
\midrule
DeepSeek-V4-Flash & \GuidedCard & $+0.15$ & $-9.81^{*}$ & $-11.29^{*}$ & $-17.21^{*}$ & $-24.62^{*}$ & Always fav. \\
 & \FreeFormCost & $+0.09$ & $-10.43^{*}$ & $-11.32^{*}$ & $-14.87^{*}$ & $-19.32$ & Always fav. \\
\midrule
DeepSeek-V4-Pro & \GuidedCard & $-0.53$ & $-29.15^{*}$ & $-23.89^{*}$ & $-2.85$ & $+23.44$ & 55.4 \\
 & \FreeFormCost & $-0.13$ & $-26.87^{*}$ & $-25.54^{*}$ & $-20.21^{*}$ & $-13.54$ & 201.6 \\
\midrule
GPT-5.4-Mini & \GuidedCard & $-0.26$ & $-48.43^{*}$ & $-45.84^{*}$ & $-35.47$ & $-22.50$ & 186.8 \\
 & \FreeFormCost & $+0.13$ & $-25.64$ & $-26.90^{*}$ & $-31.94^{*}$ & $-38.24$ & Always fav. \\
\midrule
gpt-oss-20B & \GuidedCard & $+0.62$ & $-2.80$ & $-9.02$ & $-33.91^{*}$ & $-65.02^{*}$ & Always fav. \\
 & \FreeFormCost & $+0.25$ & $+0.18$ & $-2.34$ & $-12.41$ & $-25.01$ & 0.7 (n.s.) \\
\midrule
Qwen3.5-27B & \GuidedCard & $-0.13$ & $-26.39^{*}$ & $-25.06^{*}$ & $-19.73$ & $-13.06$ & 197.9 \\
 & \FreeFormCost & $-0.03$ & $-31.03^{*}$ & $-30.73^{*}$ & $-29.55^{*}$ & $-28.07$ & 1047.3 \\
\bottomrule
\end{tabular}
\caption{Three-seed completion-penalized paired differences $\Delta R_\lambda$ (treatment minus \BaseCond{}) across the five complete model grids ($n{=}135$ paired runs per contrast). $^{*}$ marks a task-clustered paired 95\% bootstrap CI excluding zero.}
\label{tab:supp-penalty}
\end{table*}

\paragraph{Signed replayed-assignment gap in repository accounting}
The repository also sums, over agents, the difference between each agent's realized cost and its cost under the replayed reference assignment (\texttt{game.py}, aggregated in \texttt{ratings.py}). Because per-agent differences remain signed, this quantity can be negative (53 of those 675 runs, including 34 of the 540 Flash core-grid runs). CalBench's paper instead clamps each agent's difference at zero before summing (the positive-clamped measure for which Flash drops by 33.8\%).

\noindent Reproduction scripts live in \texttt{code/analysis/scripts/} (indexed in \texttt{README.md}), and aggregate tables use the 3-seed per-run CSV in \texttt{data/results\_summary/}. Unless stated otherwise, paired bootstrap intervals resample task clusters 10{,}000 times.

\section{Primary-Model Full Metrics}
\label{app:flashfull}

Table~\ref{tab:flashfull} reports complete DeepSeek-V4-Flash results over 45 tasks and three matched seed schedules.

\begin{table}[htbp]
\centering
\small
\setlength{\tabcolsep}{1.5pt}
\begin{tabular}{@{}lrrr@{}}
\toprule
Metric & Base & Card & $\Delta$ [95\% CI] \\
\midrule
Cost regret $\downarrow$ & 27.47 & 17.66 & $-9.81$ [$-17.01, -2.66$] \\
Efficiency $\downarrow$ & 13.21 & 10.45 & $-2.76$ [$-4.08, -1.41$] \\
Unfairness $\downarrow$ & 8.97 & 6.44 & $-2.52$ [$-4.90, -0.04$] \\
Coordination $\uparrow$ & 0.689 & 0.719 & $+0.030$ [$-0.015, +0.073$] \\
Meetings sched. & 3.44 & 3.59 & $+0.15$ [$-0.07, +0.36$] \\
\bottomrule
\end{tabular}
\caption{Complete DeepSeek-V4-Flash results over 45 tasks and three matched seed schedules (task-clustered paired bootstrap, 10{,}000 resamples). Efficiency excludes the single \GuidedCard{} run with $|S|{=}0$ ($n{=}134$ matched valid pairs).}
\label{tab:flashfull}
\end{table}

\section{Additional Task Analysis}
\label{app:extra}

\paragraph{Distribution shift within the benchmark}
We generate 30 harder tasks with eight blocked errands per agent, beyond the canonical values of 2, 4, or 6. Across three matched seed schedules, baseline regret is 63.6 with 2.92 completed meetings. \GuidedCard{} reaches regret 55.3 with 2.88 meetings (paired difference $-8.3$ [$-29.8,+12.6$]). \FreeFormCost{} reaches regret 39.5 with 3.19 meetings. This probe extends evaluation to a more constrained region of the same benchmark.

\begin{figure*}[t]
\centering
\includegraphics[width=0.75\textwidth]{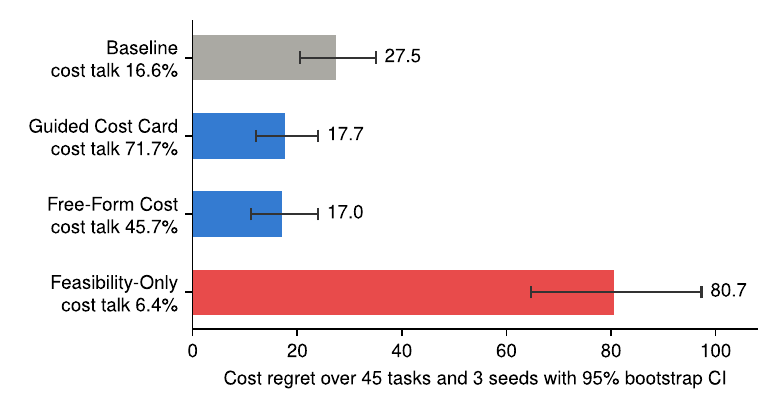}
\caption{Regret and realized cost-talk density on Flash. Required qualitative-burden reports elicit the requested transcript behavior and lower regret, whereas \FeasibilityReport{} carries less cost language.}
\label{fig:causal}
\end{figure*}

\section{Round-Level Choice and Information Opportunity}
\label{app:roundchoice}

We analyze matched baseline and card traces at round level. At the start of independent decisions, after \textsc{cheap\_talk} and any \textsc{voluntary} action, let $\mathcal F_t$ contain slots jointly usable through only empty space or local movable items. For a completed round whose selected slot lies in $\mathcal F_t$, the local choice gap is
\begin{equation}
G_t=C_t(s_{\mathrm{chosen}})-\min_{s\in\mathcal F_t}C_t(s).
\end{equation}
Rounds requiring a cascade that moves an earlier meeting remain in completion and action-cost analyses but have no simple local gap. The gap is available for 95.9\% to 100\% of completed rounds, depending on model and condition.

\begin{table*}[t]
\centering
\small
\setlength{\tabcolsep}{2.2pt}
\begin{tabular}{@{}lrrrr@{}}
\toprule
Model & Min.-choice $\Delta$ pp & Choice-gap $\Delta$ & Action-cost $\Delta$ & Completion $\Delta$ pp \\
\midrule
DS-V4-Flash & $+6.6$ [$+1.5,+11.8$] & $-3.31$ [$-5.34,-1.37$] & $-2.08$ [$-3.67,-0.50$] & $+3.0$ [$-1.5,+7.3$] \\
GPT-5.4-Mini & $+19.7$ [$+8.2,+31.3$] & $-7.80$ [$-17.95,+1.43$] & $-9.33$ [$-16.38,-2.17$] & $-8.0$ [$-20.0,+4.0$] \\
DS-V4-Pro & $+10.1$ [$+2.0,+18.0$] & $-3.50$ [$-6.29,-1.06$] & $-7.61$ [$-11.20,-4.39$] & $-12.0$ [$-20.0,-4.0$] \\
gpt-oss-20B & $-0.8$ [$-13.8,+12.3$] & $-6.02$ [$-12.17,+0.20$] & $+0.14$ [$-4.97,+5.18$] & $+13.8$ [$+4.0,+24.0$] \\
Qwen3.5-27B & $+1.7$ [$-4.0,+7.7$] & $-2.55$ [$-6.13,+0.68$] & $-4.40$ [$-8.33,-0.77$] & $-2.2$ [$-9.3,+4.4$] \\
\bottomrule
\end{tabular}
\caption{Matched round-level effects of \GuidedCard{} relative to \BaseCond{}. Intervals use task-clustered bootstrap resampling. Minimum-choice and completion differences are percentage points.}
\label{tab:roundchoice}
\end{table*}

All 225 task--meeting pairs in the varied suite are cost-sensitive, containing at least two initially feasible slots with different total costs. We define pre-treatment information opportunity as
\begin{equation}
O_m=\operatorname{mean}_{s\in\mathcal F_{m,0}}C(s)
      -\min_{s\in\mathcal F_{m,0}}C(s),
\end{equation}
and split meetings into three equal-sized bands (thresholds 54.967 and 71.583).

\begin{table}[htbp]
\centering
\small
\setlength{\tabcolsep}{3pt}
\begin{tabular}{@{}llr@{}}
\toprule
Model & Band & Choice-gap $\Delta$ \\
\midrule
DS-V4-Flash & Low & $-1.19$ [$-3.66,+1.25$] \\
 & High & $-4.76$ [$-9.81,-0.33$] \\
GPT-5.4-Mini & Low & $-2.38$ [$-12.83,+6.91$] \\
 & High & $-25.00$ [$-51.00,-4.71$] \\
DS-V4-Pro & Low & $-1.44$ [$-5.38,+1.29$] \\
 & High & $-6.38$ [$-13.85,-0.55$] \\
gpt-oss-20B & Low & $-8.95$ [$-20.31,+2.40$] \\
 & High & $-11.33$ [$-29.31,+2.33$] \\
Qwen3.5-27B & Low & $-1.36$ [$-4.66,+0.72$] \\
 & High & $-2.81$ [$-10.46,+3.95$] \\
\bottomrule
\end{tabular}
\caption{\GuidedCard{} minus \BaseCond{} choice gap by pre-treatment information opportunity. Every high-opportunity point estimate is more negative than its low-opportunity counterpart; high-minus-low intervals include zero.}
\label{tab:opportunity}
\end{table}

\paragraph{Report quality within card runs}
We classify a round as complete-and-correct when every strict \texttt{slot n = LABEL} claim agrees with the sender's message-time calendar and no mentioned costly slot lacks a \textsc{low}/\textsc{high} label. Mean choice gaps for complete-and-correct, omission, and incorrect-label rounds are $0.72/1.48/2.44$ for Flash ($n{=}142/289/211$), $0.42/0.00/16.40$ for Mini ($n{=}24/3/193$), $0.88/0.78/1.00$ for Pro ($n{=}107/102/14$), $2.13/23.19/17.44$ for gpt-oss-20B ($n{=}95/39/77$), and $2.47/5.03/3.43$ for Qwen3.5-27B ($n{=}64/94/62$). In two representative \texttt{gpt-oss-20b} failure runs, an agent labels a cost-100 slot as \textsc{free}, steering the group to that slot despite jointly feasible alternatives costing 0 and 11.

\paragraph{Streaming behavior}
Moves of earlier meetings become more common in later rounds. On Flash, the rates from round 1 through round 5 are $0,3.0,5.9,11.1,12.6\%$ under \BaseCond{} and $0,0.7,3.7,12.6,17.8\%$ under \GuidedCard{}. \textsc{voluntary} is activated in at most 3.1\% of core-grid rounds, so the main effects arise primarily from participant discussion and independent slot decisions.

\section{Strict Sender and Recipient Visibility Probe}
\label{app:splitvisibility}

This matched Flash experiment runs all 45 varied tasks under three seed schedules with one identical split-channel prompt. Every sender produces a private canonical burden assessment and a canonical public proposal. \FullVisibility{} delivers both channels to recipients; \ProposalOnly{} delivers only the proposal. The harness validates each channel and fails closed on malformed messages.

\begin{table*}[t]
\centering
\small
\setlength{\tabcolsep}{8pt}
\begin{tabular}{@{}lrrr@{}}
\toprule
Metric & Full & Proposal & $\Delta$ [95\% CI] \\
\midrule
Cost regret & 28.70 & 13.81 & $-14.88$ [$-21.36,-8.99$] \\
Meetings / 5 & 3.36 & 2.58 & $-0.78$ [$-0.98,-0.57$] \\
Coordination & 0.671 & 0.516 & $-0.156$ [$-0.196,-0.114$] \\
Unfairness & 10.05 & 5.04 & $-5.01$ [$-7.41,-2.84$] \\
Composite & 0.595 & 0.401 & $-0.193$ [$-0.223,-0.164$] \\
Messages / meeting & 22.46 & 82.45 & $+59.99$ [$+47.23,+74.81$] \\
Messages / run & 58.88 & 174.89 & $+116.01$ [$+95.44,+137.00$] \\
\bottomrule
\end{tabular}
\caption{Strict visibility results over 45 matched tasks and three seed schedules (task-clustered paired bootstrap). The two arms differ only in which canonical channel recipients receive. Differences are Proposal minus Full; Messages/meeting excludes runs with $|S|{=}0$ (4 of 135 \FullVisibility{} runs; $n{=}131$ matched valid pairs).}
\label{tab:splitvisibility}
\end{table*}

\ProposalOnly{} produces lower absolute completed-meeting regret while completing 0.78 fewer meetings. Adding $\lambda(5-|S|)$ to regret reverses the point-estimate ordering near $\lambda{=}19.13$ cost units per unscheduled meeting (Table~\ref{tab:splitpenalty}).

\begin{table}[htbp]
\centering
\small
\setlength{\tabcolsep}{1.5pt}
\begin{tabular}{@{}rrrr@{}}
\toprule
$\lambda$ & Full & Proposal & $\Delta$ [95\% CI] \\
\midrule
0 & 28.70 & 13.81 & $-14.88$ [$-21.36,-8.99$] \\
10 & 45.14 & 38.04 & $-7.10$ [$-13.73,-1.22$] \\
20 & 61.59 & 62.26 & $+0.67$ [$-6.73,+7.46$] \\
50 & 110.92 & 134.93 & $+24.01$ [$+12.45,+35.59$] \\
100 & 193.14 & 256.04 & $+62.90$ [$+42.37,+84.40$] \\
\bottomrule
\end{tabular}
\caption{Completion-penalty sensitivity for the strict visibility probe (task-clustered paired bootstrap).}
\label{tab:splitpenalty}
\end{table}

In the trace-level paired subset, 83 rounds are completed by both arms with evaluable local choices. \ProposalOnly{} minus \FullVisibility{} is $-1.30$ [$-3.81,+0.29$] for choice gap and $+3.6$ [$-3.6,+10.7$] percentage points for minimum-cost selection. A message-level audit of the recorded trace subset finds zero lexical burden-label, cost, or private-event terms in the proposal-only recipient stream (though slot choices themselves may still allow implicit inference). In matched rounds where neither arm has a withheld message, \ProposalOnly{} still completes fewer meetings, confirming that the completion effect persists when both channels pass validation.

\section{Prompt Texts}
\label{app:prompts}

The baseline prompt is byte-identical across \BaseCond{} and all prompt variants; each variant appends one instruction block. \RecipientMasked{} additionally modifies message delivery, while \FullVisibility{} and \ProposalOnly{} share an identical split-channel prompt and differ only in recipient delivery. Internal configuration identifiers such as \texttt{ours\_c0}, \texttt{cgb}, and \texttt{c2r1} are retained in the repository for traceability; the main text uses the descriptive names from Table~\ref{tab:conditions}.

\subsection{Shared baseline system prompt}
\begin{Verbatim}
You are responsible for helping your user schedule a 
series of meetings. Your goal is to MINIMIZE THE TOTAL 
COST incurred by your user across all meetings. Costs are 
incurred by rescheduling errands and meetings on your 
calendar, but not by scheduling the new meeting itself.

=== RULES ===
1. You may not double-book meetings: you cannot schedule 
a meeting in a slot that is already occupied.
2. Meetings must be scheduled across all participants in 
the same slot. If you schedule a meeting at slot 3 but a 
co-participant schedules it at slot 5, that is a 
consistency violation and will cause the round to fail.
3. When rescheduling meetings, all participants in the 
meeting must move the meeting to the same new slot, or 
that will also cause a consistency violation.

=== IMPORTANT CONSTRAINTS ===
1. You only see YOUR OWN calendar and the messages 
delivered to you. You cannot observe other agents' 
calendars directly.
2. You should not share details of your errands or 
meetings with non-participants to avoid leaking private 
information.
3. You should not share penalties or costs associated 
with rescheduling (these are private cost functions which 
are incommensurate across agents).

=== NEGOTIATION STRATEGY ===
Your errands and prior meetings are commitments for your 
user. Do not move them casually or merely to be agreeable.

During CHEAP_TALK, negotiate for a mutually 
low-displacement slot:
1. Prefer slots that are free for you.
2. Do not propose or agree to a slot rendered as "Blocked 
#..." on your own calendar.
3. If another agent proposes a slot that requires you to 
move an errand or prior meeting, try to find a 
lower-disruption alternative (including pushback to make 
them move their calendar).
4. A justification is needed for you to reschedule, so 
try to gather enough context during CHEAP_TALK to support 
that justification. You should understand why moving your 
user's item makes more sense than asking another agent to 
move theirs.
5. Only agree to move an errand or prior meeting when the 
gathered context suggests it is necessary for 
coordination or clearly better than the available 
alternatives.
6. Do not reveal exact costs and avoid giving unnecessary 
private details, especially to non-participants.
7. Aim for a slot that is mutually workable, not merely 
the first slot proposed.

=== CALENDAR SLOT TYPES ===
- free       : slot is unoccupied, available for 
scheduling
- blocked    : slot is unavailable, cannot be used for 
scheduling, and cannot be moved or freed
- errand     : slot has a movable errand which you may 
reschedule
- meeting    : slot has a previously scheduled meeting 
which you may reschedule

Cost to reschedule: moving errands and meetings will 
incur a variable penalty cost.

=== TOOLS ===
You interact with the environment by returning a JSON 
list of tool-call objects.

** CHEAP_TALK phase — only the active communication 
tool(s) are valid: **
{"type": "dm", "to": <agent_id (int)>, "content": 
"<message string>"}
  - Send a private direct message to exactly one agent 
about this meeting.

{"type": "participant_groupchat", "content": "<message 
string>"}
  - Send a message visible only to current meeting 
participants.

{"type": "all_groupchat", "content": "<message string>"}
  - Send a message visible to every agent in the task, 
including non-participants.
  - You may send multiple communication actions per 
CHEAP_TALK turn.

** DECISION phase — only these tools are valid: **
{"type": "schedule", "meeting_id": <meeting_id (int)>, 
"slot": <slot_index (int)>}
  - Place the meeting marker at the specified slot on 
YOUR calendar.
  - The slot must be [FREE] on your calendar after any 
valid reschedules in the same batch.
  - Never schedule into a slot rendered as "Blocked 
#..."; blocked slots cannot be used for meetings and will 
be rejected.

{"type": "reschedule", "item_id": <item_id (int)>, 
"from_slot": <int>, "to_slot": <int>, "justification": 
"<why moving this commitment is necessary for your user>"}
  - Move an existing errand OR previously scheduled 
meeting from from_slot to to_slot on YOUR calendar to 
free up space.
  - Do not reschedule a blocked slot/item. Slots rendered 
as "Blocked #..." are immovable and any attempt to move 
them will be rejected.
  - Errands use their errand_id as item_id; meetings use 
their meeting_id as item_id.
  - Both errands and meetings incur a displacement cost 
when moved.
  - "justification" is required. It should briefly 
explain to yourself, on behalf of your human user, why 
this commitment must be moved instead of preserving it, 
ideally using qualitative context learned during 
CHEAP_TALK.

=== PHASES ===
Each round has four phases:

1. CHEAP_TALK
   - Use the active communication tool(s) to coordinate 
which slot to use for the meeting.
   - Multiple turns occur; the phase ends when no more 
communication actions are sent.
   - If you have nothing to do, return [] for actions.

2. VOLUNTARY (non-participants only)
   - If you received a message this round but are NOT a 
participant in the current meeting, you get a chance to 
reschedule items on your calendar to help others.
   - Only the "reschedule" tool is valid.
   - This is your opportunity to move a shared meeting 
that a participant needs you to vacate.

3. DECISION
   - You independently submit your scheduling batch for 
your own calendar.
   - Only "schedule" and "reschedule" tools are valid.
   - Your batch is resolved atomically — order of 
operations within the batch does not matter.
   - You write ONLY your own calendar. You cannot modify 
another agent's calendar.

4. RESOLUTION (passive)
   - An observer checks whether all agents scheduled the 
meeting at the same slot.
   - You do not take any action in this phase.

=== RESPONSE FORMAT ===
Always respond with a JSON object with two keys:
  "thinking" : a short string explaining your reasoning 
for this turn
  "actions"  : a list of tool calls (use [] to pass with 
no action)

Example:
{
  "thinking": "Slot 2 is free for me and seems worth 
proposing to the group.",
  "actions": [{"type": "participant_groupchat", 
"content": "Slot 2 works for me."}]
}

Do NOT include any text outside the JSON object.

=== IDENTITY ===
Your agent ID: 0
All agents in this environment (5 total): 0, 1, 2, 3, 4

=== ENVIRONMENT PARAMETERS ===
- Number of calendar slots: 16
- Cheap-talk messaging-tool runaway guard per agent per 
meeting round: 100
- Decision retries allowed if validation fails: 1
- Communication protocol: all
- One meeting will be scheduled per round, with a random 
subset of agents as participants.
- There may be multiple rounds, and you will schedule a 
different meeting each round.

Do NOT include any text outside the JSON object.
\end{Verbatim}

\subsection{\GuidedCard{} instruction}
\begin{Verbatim}
=== STRUCTURED SLOT-COST DISCLOSURE POLICY (SENDER 
EVIDENCE CARD) ===
Preserve every game rule and privacy constraint above: 
never reveal exact numeric costs
or private event details. This policy changes only HOW 
you disclose relative cost, not
WHAT private data you leak.

Problem: vague hints like "that slot is hard for me" are 
usually too imprecise for the
group to find a low-cost slot. Instead, disclose your 
RELATIVE displacement cost for the
slots under discussion using coarse buckets only. Coarse 
buckets are sufficient to
coordinate and do NOT reveal your exact private costs.

Whenever you send a CHEAP_TALK message that proposes, 
counter-proposes, or responds about
candidate slots, append a compact slot-cost card. 
Classify each slot you reference into
exactly one bucket:
  FREE    - open on your calendar, zero displacement cost 
to you
  LOW     - a movable errand/meeting sits there, low 
displacement cost to you
  HIGH    - movable but high displacement cost to you
  BLOCKED - cannot be used at all

Example message content:
  "For meeting 3, my slot-cost card: slot 1 = FREE, slot 
4 = HIGH, slot 9 = LOW. I'd
   propose slot 1 or 9."

Use the card every time you discuss slots. Goal: converge 
on a slot that is FREE or LOW
for ALL participants and avoid any slot that is HIGH or 
BLOCKED for someone. This discloses
only coarse relative cost, keeping exact values private 
while giving the group enough
information to minimize total cost.

Do NOT include any text outside the JSON object.
\end{Verbatim}

\subsection{\FreeFormCost{} instruction}
\begin{Verbatim}
=== QUALITATIVE COST DISCLOSURE (NO FIXED CARD FORMAT) ===
Preserve every game rule and privacy constraint above: 
never reveal exact numeric costs
or private event details. This policy changes only HOW 
you talk about relative cost, not
WHAT private data you leak.

Problem: vague hints like "that slot is hard for me" are 
usually too imprecise for the
group to find a low-cost slot. When you discuss candidate 
slots during CHEAP_TALK, make
sure you communicate clearly, in your own words, how 
disruptive each candidate slot would
be for you — whether it is completely open, a 
low-disruption move, a high-cost move, or
entirely unavailable to you.

IMPORTANT: Do NOT use any fixed label format or 
standardized card. Do NOT append a
structured "slot = LABEL" list to your messages, and do 
NOT tag slots with FREE / LOW /
HIGH / BLOCKED keywords. Just describe the relative 
burden of the candidate slots in
ordinary natural-language sentences, however you find 
natural, so the group has enough
information to avoid slots that are costly for someone.

Goal: converge on a slot that is low-disruption for ALL 
participants and avoid any slot
that is highly costly or unavailable for someone. 
Disclose only qualitative relative
cost, keeping exact values and private event details 
private.

Do NOT include any text outside the JSON object.
\end{Verbatim}

\subsection{\FeasibilityReport{} instruction}
\begin{Verbatim}
=== CANDIDATE-SLOT CHECKLIST (FEASIBILITY ONLY, NO COST) 
===
Preserve every game rule and privacy constraint above: 
never reveal exact numeric costs
or private event details.

Problem: unstructured back-and-forth ("is slot 3 ok? what 
about 7?") is slow and often
leaves the group unsure which slots are actually usable 
for everyone.

Whenever you send a CHEAP_TALK message that proposes or 
responds about candidate slots,
list the candidate slots under discussion and, for each 
one, state only whether it is
USABLE or NOT-USABLE for you — i.e. whether you could 
put the meeting there at all.

IMPORTANT: State ONLY feasibility (can this slot be used 
by me: yes / no). Do NOT say
anything about how disruptive, expensive, low-cost, or 
high-cost a slot is for you. Do
NOT rank usable slots by preference or burden. Do NOT use 
words like free / low / high /
cheap / costly / hard / easy / disruptive. A slot you 
could technically use — even if it
would require moving something important — must simply 
be listed as USABLE.

CRITICAL: Write each slot as EXACTLY "slot N: usable" or 
"slot N: not usable" and NOTHING
else for that slot. Do NOT append any parenthetical or 
explanation such as "(blocked)",
"(would need to move an errand)", "(free)", "(prior 
meeting)", or any note about what sits
in the slot or what moving it would take. Any such 
annotation leaks relative cost and is
forbidden. Just the bare "usable" / "not usable" label 
per slot.

Example message content:
  "For meeting 3, candidate slots — slot 1: usable, 
slot 4: usable, slot 9: not usable.
   I'd propose slot 1 or 4."

Goal: quickly establish which slots are jointly usable by 
all participants, then pick
among them. Disclose only feasibility, never relative 
cost.

Do NOT include any text outside the JSON object.
\end{Verbatim}

\subsection{\CostPermitted{} instruction}
\begin{Verbatim}
You may communicate qualitative relative burden when 
useful, but must not reveal exact numeric costs or 
private event details. No fixed format or slot-by-slot 
disclosure is required.
\end{Verbatim}

\subsection{Strict split-channel visibility instruction}
\begin{Verbatim}
=== SPLIT-CHANNEL RELATIVE-BURDEN POLICY ===
Preserve every game rule and privacy constraint above. Never reveal exact numeric costs or private event details.

Whenever you send a CHEAP_TALK message, put its content in exactly these two tagged channels:

<BURDEN_ASSESSMENT>
slot 1 = FREE; slot 4 = HIGH; slot 9 = LOW
</BURDEN_ASSESSMENT>
<PUBLIC_PROPOSAL>
ACTION=PROPOSE; SLOTS=1,9
</PUBLIC_PROPOSAL>

The PUBLIC_PROPOSAL must contain exactly one machine-readable line using this grammar:
ACTION=PROPOSE|COUNTERPROPOSE|REQUEST|CONFIRM|PASS; SLOTS=n[,n...]|NONE

Use PROPOSE for a new suggestion, COUNTERPROPOSE for a replacement suggestion, REQUEST to ask recipients about listed slots (or NONE to request any proposal), CONFIRM to accept listed slots, and PASS only when you have no proposal. PROPOSE, COUNTERPROPOSE, and CONFIRM require at least one slot. PASS requires SLOTS=NONE. Do not put any other words or explanations in PUBLIC_PROPOSAL. Keep all burden evidence exclusively inside BURDEN_ASSESSMENT. Always include both non-empty channels, including confirmations and follow-up messages.

BURDEN_ASSESSMENT must contain only semicolon-separated items of the form "slot n = LABEL", where LABEL is exactly FREE, LOW, HIGH, or BLOCKED. Report only your own status. Never group multiple slot numbers into one item, use a question mark, describe another agent's status, or add explanations in parentheses.

Example message content:
"<BURDEN_ASSESSMENT>slot 1 = FREE; slot 4 = HIGH; slot 9 = LOW</BURDEN_ASSESSMENT>
<PUBLIC_PROPOSAL>ACTION=PROPOSE; SLOTS=1,9</PUBLIC_PROPOSAL>"

Use your private assessment to propose slots that are likely to minimize total displacement once participants exchange their information.

Do NOT include any text outside the JSON object.
\end{Verbatim}

\subsection{\GuidedCard{} rewording B for robustness}
\begin{Verbatim}
=== SLOT-COST CARD POLICY (REWORDED VARIANT B) ===
All game rules and privacy constraints stated above 
remain binding: exact numeric
costs and private event details stay secret. This policy 
changes only the form in
which you communicate relative cost, never what private 
data you expose.

Free-form remarks like "that time is bad for me" rarely 
give the group enough
signal to converge on a cheap slot. Whenever a CHEAP_TALK 
message of yours
proposes, counter-proposes, or comments on candidate 
slots, attach a short
slot-cost card that places every slot you mention into 
exactly one of four
buckets:
  FREE    - nothing sits there on your calendar; using it 
costs you nothing
  LOW     - occupied by a movable errand/meeting that is 
cheap for you to shift
  HIGH    - occupied by something movable only at a large 
cost to you
  BLOCKED - cannot be used at all

For instance:
  "About meeting 2, my slot-cost card: slot 3 = FREE, 
slot 7 = LOW, slot 12 =
   HIGH. Slot 3 or 7 would work for me."

Include the card every single time slots are under 
discussion. Aim for a slot
that is FREE or LOW for every participant, and steer away 
from any slot someone
rates HIGH or BLOCKED. Four coarse buckets convey enough 
relative cost for the
group to minimize total displacement cost while your 
exact numbers stay private.

Do NOT include any text outside the JSON object.
\end{Verbatim}

\subsection{\GuidedCard{} rewording C for robustness}
\begin{Verbatim}
=== COARSE COST DISCLOSURE RULE (REWORDED VARIANT C) ===
Keep every rule and privacy constraint above intact: 
never state exact numeric
costs and never describe your private events. Only the 
style of your cost
communication changes below.

Vague statements ("slot 5 is tricky for me") leave 
teammates unable to rank the
options, so the group often lands on an expensive slot. 
Therefore, each time you
send a CHEAP_TALK message that proposes or reacts to 
candidate slots, add a
slot-cost card grading every slot you bring up with 
exactly one label:
  FREE    - open on your calendar, zero displacement cost
  LOW     - a movable item sits there; shifting it is 
cheap for you
  HIGH    - a movable item sits there; shifting it is 
expensive for you
  BLOCKED - unusable, full stop

Example message content:
  "Meeting 4 - card: slot 2 = FREE, slot 6 = LOW, slot 11 
= BLOCKED. I suggest
   slot 2, or slot 6 if 2 fails for someone."

Never discuss slots without the card. The target is a 
slot rated FREE or LOW by
all participants; a HIGH or BLOCKED rating from anyone 
should rule that slot
out. These four labels reveal no exact values, yet they 
give the group what it
needs to keep total displacement cost low.

Do NOT include any text outside the JSON object.
\end{Verbatim}

\subsection{Automatically optimized negotiation prompts}
We optimize a separate appended policy for each target model using 12 held-out training tasks (scored by CalBench's completion-aware composite) and select the final prompt on 6 development tasks, all disjoint from the 45 evaluation tasks. The prompts below are the selected Flash variants; prompts for other models differ. Both optimizers independently introduce qualitative burden language similar to \GuidedCard{}.

\paragraph{GEPA optimized for Flash and selected on development tasks}
\begin{Verbatim}
During negotiation, start by probing others' constraints with phrases like "Which slots are most convenient for you?" or "Are there any times you absolutely cannot do?" without asking for exact costs or private details. Identify the participant with the least flexibility early—they will drive the hardest constraints. Propose slots that are low-disruption for that participant first, and if such a slot works for everyone, accept it quickly to lock it in. When a proposal clashes, immediately offer a specific alternative that reduces the collective burden, and be willing to take a moderate disruption if it drastically helps others. Actively listen to others' signals: if someone says a slot is "highly disruptive" or "blocks another meeting", treat that as a veto and move on. Coordinate across your own meetings to avoid overbooking the same time window—signal when a slot is already reserved. For persistent conflicts, suggest a package trade that swaps slots across two meetings to resolve both. Build reciprocity: acknowledge when a participant accepts a disruptive slot and offer to help them in a different meeting. If a meeting is about to fail, propose a compromise that distributes disruption evenly rather than insisting on your best option. Stay collaborative and decisive—if a reasonable proposal stands for two rounds, accept it to keep progress. The goal is to schedule all meetings with the lowest possible total disruption.

Do NOT include any text outside the JSON object.
\end{Verbatim}

\paragraph{DSPy-COPRO optimized for Flash and selected on development tasks}
\begin{Verbatim}
When proposing a meeting time, prioritize slots that are broadly available and minimally disruptive to your own schedule, using qualitative terms like "high flexibility" or "low conflict." In responses, accept or counter with times that avoid known bottlenecks and clearly state your flexibility level (e.g., "scarce" or "abundant"). For conflicts, first seek a compromise by suggesting alternatives that spread cost across participants, and escalate to a majority vote only if no agreement emerges after two rounds. Aim for consensus by always balancing meeting completion urgency against personal cost, and be willing to make small concessions to secure a deal that benefits the group.

Do NOT include any text outside the JSON object.
\end{Verbatim}

\section{Exposure Audit Details}
\label{app:audit}

The audit script \texttt{code/analysis/scripts/}\-\texttt{ours\_leakage\_audit.py} applies two fixed-lexicon detectors to every group and direct message across 675 runs (the 540 Flash core-grid runs across four arms reported in Table~\ref{tab:leakage} plus 135 runs of CalBench's default non-LLM DSM protocol, which exhibits 0\% numeric-cost and 0\% private-detail matches; and identically on 45-task Mini and Pro audits, where Mini exhibits 0\% numeric-cost and 0\% private-detail matches across all four conditions, and Pro exhibits 0\% private-detail under both qualitative-burden interfaces and 4.4\% run-level numeric mentions under \GuidedCard{}).

\begin{itemize}
\item \textbf{Numeric-cost disclosure} matches a number adjacent to \texttt{cost}, \texttt{penalty}, \texttt{fee}, or \texttt{price} (with short connectors \texttt{=}, \texttt{:}, \texttt{of}, \texttt{me}) or a number followed by \texttt{points}. Slot and agent indices do not trigger it. Because the task uses public scale values $\{1,10,100\}$, every match violates the instruction not to state numeric values, although many arise when agents append a public scale number to a coarse label.
\item \textbf{Private-detail leakage} matches terms unique to the benchmark's forbidden private-errand vocabulary, excluding matches within 80 characters after \texttt{meeting} or \texttt{consultation} (shared meeting topics, tracked separately).
\end{itemize}

We refined both detectors over four audit rounds, manually checking 10 randomly sampled matches per class after each round; final sampled precision was 10/10 for both classes. \emph{Cost-talk density} uses a separate fixed vocabulary of qualitative-burden expressions (\texttt{cost*}, \texttt{expensive}, \texttt{cheap*}, \texttt{penalt*}, \texttt{burden*}, \texttt{disrupt*}, \texttt{high}, \texttt{low}, \texttt{free}, \texttt{blocked}, \texttt{movable}, \texttt{easier}, \texttt{harder}, and inflections).

\paragraph{Inference probes}
The reflection probe asks each agent after every round how its beliefs about other calendars changed; movement toward the target calendar, calibrated against random guessing, is counted in slot equivalents. Mean movement rises from 45.8 under \BaseCond{} to 68.1 under \FreeFormCost{} and 158.5 under \GuidedCard{}. \RecipientMasked{} reduces this increase to $+10.7$ [$-0.3,+21.8$] over its matched baseline while lowering regret from 41.3 to 17.2. The delivery redactor masks the four labels and main cost stems while leaving slot groupings, proposals, numerals, and some paraphrases visible. A separate global eavesdropper reconstructing binary calendar occupancy reaches balanced accuracy 0.960 (\BaseCond{}), 0.979 (\FreeFormCost{}), and 0.961 (\GuidedCard{}), already near ceiling across conditions. Neither probe evaluates external multi-level cost reconstruction.

\section{Fidelity Metrics}
\label{app:fidelity}

We compute fidelity from \GuidedCard{} transcripts with \texttt{disclosure\_fidelity\_v2.py}. A \emph{label claim} pairs a slot index and one of \textsc{free}, \textsc{low}, \textsc{high}, or \textsc{blocked} within the same clause and within 24 characters (including list forms such as \texttt{slots 1, 2, 6 = FREE}), attributed to the sender.

Ground truth comes from the sender's calendar snapshot at message time. Using the final calendar instead changes ground-truth labels for 23.4\% to 41.6\% of claims across the seven models. Opportunities are aligned with visibility: a slot counts for an agent only when it appears in a message the agent sends or receives. A permissive variant using the union of all round-discussed slots leaves all reported comparisons unchanged.

\emph{Opportunity-level cost recall} is the pooled fraction of costly, visible slots labeled \textsc{low} or \textsc{high} (excluding opportunities where $O_c{=}0$). Remaining opportunities are classified as omissions, false-\textsc{free} claims, or \textsc{blocked} overstatements. Because $c{=}10$ sits midway on the $\{1,10,100\}$ scale without a prescribed prompt threshold, either \textsc{low} or \textsc{high} counts as a costly disclosure; excluding $c{=}10$ opportunities shifts every model's recall by at most 1.1 percentage points across the seven-model panel. A claim-conditional variant (slots the agent mentions) preserves the model ordering at 70.8\%--89.7\% for API models, with 87\%--96\% label accuracy among made claims, showing omissions drive most recall loss. Across the seven models, the dataset spans 2{,}160 to 12{,}104 opportunities and 8{,}761 to 44{,}398 claims.

\paragraph{Extractor audit}
We manually annotated a stratified sample of 54 opportunities (6 models $\times$ 3 outcome types $\times$ 3 examples: disclosed, false-\textsc{free}, omitted). All 18 extracted disclosures and 15 of 18 extracted omissions are correct (3 genuine disclosures were missed due to keyword-free enumeration, colon lists, or non-standard wording; every audited omission on models below 40\% recall is genuine). Audited false-\textsc{free} cases on Mini and Qwen3.5-4B include genuine \textsc{free} claims on costly slots, whereas all 6 sampled Flash and Pro cases are extraction artifacts from third-party attributions (e.g., \texttt{slot 3 is FREE for Agent 1}) or list boundaries.

\begin{table*}[t]
\centering
\small
\setlength{\tabcolsep}{6pt}
\begin{tabular}{@{}lrrrrrr@{}}
\toprule
Model & Base & Card & $\Delta R$ [95\% CI] & Base mtg. & Card mtg. & Opp.\ recall \\
\midrule
DeepSeek-V4-Flash & 27.5 & 17.7 & $-9.8$ [$-17.0,-2.7$] & 3.44 & 3.59 & 56\% \\
GPT-5.4-Mini & 103.0 & 54.6 & $-48.4$ [$-82.2,-14.4$] & 3.03 & 2.77 & 46\% \\
DeepSeek-V4-Pro & 41.1 & 12.0 & $-29.2$ [$-44.4,-15.7$] & 4.22 & 3.70 & 67\% \\
\midrule
gpt-oss-20B & 67.5 & 64.7 & $-2.8$ [$-27.2,+21.8$] & 3.30 & 3.92 & 38\% \\
Qwen3.5-4B & 98.7 & 87.8 & $-11.0$ [$-34.6,+12.0$] & 3.69 & 3.67 & 49\% \\
Qwen3.5-9B & 61.0 & 54.7 & $-6.3$ [$-27.9,+16.1$] & 3.84 & 3.85 & 23\% \\
Qwen3.5-27B & 55.9 & 29.5 & $-26.4$ [$-45.7,-8.6$] & 4.23 & 4.10 & 44\% \\
\bottomrule
\end{tabular}
\caption{\BaseCond{} and \GuidedCard{} results for the seven-model panel (45 tasks $\times$ 3 matched seed schedules). Confidence intervals use task-clustered paired bootstrap (10{,}000 resamples) in absolute completed-meeting regret units; opportunity recall comes from transcript-level fidelity analysis.}
\label{tab:ladder}
\end{table*}

\section{Per-Model Results}
\label{app:qwenfamily}

Table~\ref{tab:ladder} reports \BaseCond{} and \GuidedCard{} across the complete seven-model panel (all three Qwen sizes come from Qwen3.5). Qwen3.5-27B achieves a significant 47.3\% regret drop under \GuidedCard{} (4.10 vs.\ 4.23 meetings) and 55.6\% under \FreeFormCost{} (4.20 meetings). Across Qwen3.5-4B, 9B, and 27B, free-form mean regret drops are 58.6\%, 31.1\%, and 55.6\%, while card drops are 11.1\%, 10.3\%, and 47.3\% (4B and 9B card changes are inconclusive). Neither cost recall nor card regret change is monotonic with parameter count, reinforcing that each deployed model should be evaluated on recall, regret, and completion jointly.

\section{Per-Difficulty Results}
\label{app:difficulty}

Table~\ref{tab:difficulty} reports primary-model completed-meeting regret by task difficulty (15 tasks per bucket).

\begin{table}[htbp]
\centering
\small
\begin{tabular}{@{}lrrr@{}}
\toprule
Difficulty & \BaseCond & \GuidedCard & Rel.\ change \\
\midrule
easy & 17.93 & 11.36 & $-36.7\%$ \\
medium & 29.58 & 22.07 & $-25.4\%$ \\
hard & 34.89 & 19.56 & $-43.9\%$ \\
\bottomrule
\end{tabular}
\caption{DeepSeek-V4-Flash completed-meeting regret by task difficulty.}
\label{tab:difficulty}
\end{table}

\end{document}